\pdfoutput=1
\documentclass[twocolumn]{aastex631}
\graphicspath{{./}{figures/}}
\usepackage[T1]{fontenc}

\usepackage{soul}
\usepackage{amsmath}
\usepackage{natbib}
\usepackage{hyperref}
\usepackage{ulem}
\usepackage{float}
\shorttitle{JWST/NIRCam view of IRDC}
\shortauthors{O.~R. Jadhav et al.}

\begin{document}
%\title{The Hub-Filament System in G286.21+0.17: Insights from JWST and ALMA into forming massive protocluster}
% \title{An Near-Infrared Inspection of Galactic Snake IRDC using James Webb Space Telescope (JWST)- NirCam}
%\title{James Webb Space Telescope Reveals Embedded Stellar Population within Galactic Infrared-Dark Cloud}
%\title{Peering through the Dark: JWST Probes the Embedded Stellar Population in the Galactic Infrared-Dark Cloud}
\title{Peering through the Dark: The Embedded Stellar Population and Initial Mass Function toward Two Subregions of the Galactic Infrared Dark Cloud G11.11$-$0.12 Revealed by JWST}

\author[0000-0001-6725-0483]{O.~R. Jadhav.}
\affiliation{Astronomy \& Astrophysics Division, Physical Research Laboratory, Navrangpura, Ahmedabad 380009, India.}
\affiliation{Indian Institute of Technology Gandhinagar Palaj, Gandhinagar 382355, India.}
\email{omkar@prl.res.in}

\author[0000-0001-5731-3057]{Saurabh Sharma}
\affiliation{Aryabhatta Research Institute of Observational Sciences, Manora Peak, Nainital 263002, India.}

\author[0000-0002-7507-7227]{Avinash Ck}
\affiliation{Instituto Nacional de Astrofísica, Óptica y Electrónica, Luis Enrique Erro 1, Tonantzintla 72840, Puebla.}

\author[0000-0001-6725-0483]{L.~K. Dewangan}
\affiliation{Astronomy \& Astrophysics Division, Physical Research Laboratory, Navrangpura, Ahmedabad 380009, India.}

\author[0000-0002-4677-0516]{Divakara Mayya}
\affiliation{Instituto Nacional de Astrofísica, Óptica y Electrónica, Luis Enrique Erro 1, Tonantzintla 72840, Puebla.}

\author[0000-0002-7367-9355]{A.~K. Maity}
\affiliation{Faculty of Engineering, Gifu University, 1-1 Yanagido, Gifu 501-1193, Japan.}

%\author[0000-0002-2726-1388]{Moustafa Salouci}
%\affiliation{Strategic Planning and Institutional Identity Administration, King Faisal University, Al-Ahsaa 31982, Saudi Arabia}

%\author[0000-0003-4941-5154]{A. Haj Ismail}
%\affiliation{College of Humanities and Sciences, Ajman University, 346 Ajman, United Arab Emirates}

\begin{abstract}
We present deep \textit{JWST}/NIRCam observations of two subregions (SF1 and SF2) in the infrared dark cloud (IRDC) G11.11$-$0.12 to investigate the low-mass stellar population and the low-mass end of the stellar initial mass function (IMF). The observations reach limiting magnitudes of $\sim$27 mag in F115W and $\sim$24 mag in F356W, improving the sensitivity by $\sim$7.5 mag over UKIDSS and revealing a substantially larger population of faint sources. 
After correcting for incompleteness and statistically subtracting field-star contamination, the derived IMF over $0.2$--$0.8~M_\odot$ shows a clear turnover at $\sim$0.3~$M_\odot$ and a high-mass-side slope of $\Gamma=-1.23\pm0.23$ (across SF1 and SF2), consistent with the Salpeter value. Thus, despite the deeply embedded and highly structured environment, the measured IMF is broadly consistent with those reported for young stellar populations in less obscured environments. At fainter magnitudes, we identify an excess population of sources within the subregions extending into the planetary-mass regime ($\sim$5--7 $M_{\rm Jup}$) predicted by 3 Myr evolutionary models, suggesting a population of candidate very-low-mass and planetary-mass objects. This is the first study in which the stellar mass distribution of an IRDC is constrained down to the subsolar regime, revealing an extended faint population and providing new insights into low-mass and substellar star formation in this highly obscured IRDC.

\end{abstract}
	%We present a comprehensive photometric analysis of toward G11 molecular cloud using {\it JWST}/NIRCam observations in the F115W, F200W, F356W, and F444W filters, focusing on the G11P1 and G11P6 sub-regions. Photometry was performed on the {\it JWST}/NIRCam images using the DOLPHOT package, reaching depths of $\sim$29 mag in the short-wavelength (F115W and F200W) filters and (F356W and F444W) $\sim$25 mag in the long-wavelength filters. The comparison of observed main sequence with theoretical isochrones indicates that the detected stellar population extends to masses as low as $\sim0.03 M_\odot$, which is below the canonical brown-dwarf limit. The $[{\rm F200W}]-[{\rm F356W}]$ versus $[{\rm F356W}]-[{\rm F444W}]$ color–color diagrams, combined with the derived extinction, reveal a foreground stellar population characterized by $A_{\rm V}\sim2$–3 mag. After accounting for this foreground contribution, the extinction maps show substantial obscuration, with $A_{\rm V}$ reaching $\sim100$ mag toward both sub-regions. We further construct the initial mass function (IMF) for G11P1 over the mass range $0.28\lesssim M/M_\odot\lesssim0.79$, obtaining a slope of $\Gamma=-1.27\pm0.27$, consistent with the canonical Salpeter slope. These results provide new insights into the embedded stellar population of G11, extending its characterization into the substellar regime and constraining the extinction properties and stellar mass distribution of the cloud.
	
%\end{abstract}

\section{Introduction}
\label{sec:intro}

The stellar initial mass function (IMF) describes the distribution of stellar masses at birth and is one of the fundamental outcomes of the star formation process. It is commonly expressed as a power law \citep{Salpeter_1995},

\begin{equation}
dN/dM \propto M^{-\alpha},
\end{equation}

where $\alpha$ is the slope of the mass distribution. Alternatively, the IMF can be expressed in logarithmic mass intervals as ($dN/d\log M\propto M^\Gamma$), where ($\Gamma=1-\alpha$). \citet{Salpeter_1995} first derived an IMF slope of $\alpha=2.35$ (equivalently $\Gamma=-1.35$) for stars more massive than $\sim$0.5 $M_\odot$. Subsequent studies showed that the IMF flattens toward lower masses, leading to the broken power-law formulation of \citet{Kroupa_2001} and the log-normal prescription of \citet{Chabrier_2003}, while preserving a Salpeter-like high-mass slope.

Infrared Dark Clouds (IRDCs) appear as dark extinction features against the bright Galactic mid-infrared (MIR) background \citep{carey98,Simon_2006}. They are among the coldest ($\sim$10--20 K) and densest ($n({\rm H_2})\sim10^4$--$10^5$ cm$^{-3}$) structures in the interstellar medium and are widely regarded as the earliest observable stages of massive star and cluster formation \citep{rathborne06,Chambers_2009}. Their high column densities and relatively pristine environments make them excellent laboratories for investigating the origin of stellar mass distributions.

Despite their importance, deriving the stellar IMF in IRDCs remains challenging. The combination of extreme extinction, severe stellar crowding, and the limited sensitivity and angular resolution of previous infrared (IR) facilities has prevented the detection of the complete embedded stellar population. Therefore, many studies have relied on the core mass function (CMF), which describes the mass distribution of dense molecular cores, as a proxy for the stellar IMF. Several surveys have reported CMF slopes similar to the Salpeter IMF \citep{Alves_2007,Andre_2010,Offner_2014,Konyves_2015,Cheng_2018,Liu_2018}, suggesting that stellar masses may partly originate from cloud fragmentation. However, competitive accretion, core growth, dynamical evolution, and stellar feedback can substantially modify the stellar mass distribution, particularly in massive star-forming regions \citep{Offner_2014}. Establishing the connection between the CMF and the IMF therefore requires resolving the embedded stellar population directly.

The unprecedented sensitivity and angular resolution of the \textit{James Webb Space Telescope} (JWST) have opened a new window into investigating this problem. Deep Near Infrared Camera (NIRCam) imaging can detect extremely faint stellar and substellar objects through tens of magnitudes of visual extinction while simultaneously resolving crowded embedded clusters that were inaccessible to previous facilities such as {\it Spitzer}, United Kingdom Infrared Telescope (UKIRT), and  Variables in the Vía Láctea (VVV). Recent JWST studies have demonstrated the ability to derive IMFs into the brown dwarf regime, reveal previously hidden embedded clusters, and investigate possible environmental variations in the IMF \citep{Defurio_2025,Andersen_2026,Luhman_2026}.

In this paper, we investigate the filamentary IRDC G11.11$-$0.12, commonly known as the ``Snake'' nebula (hereafter G11), which is at a distance of $\sim$2.92 kpc and extends over 27 pc \citep{dewangan24x}. Numerous observations have identified dense molecular clumps and cores, young stellar objects, water masers, and 6.7 GHz Class II methanol masers throughout the cloud, establishing G11 as an active site of early massive star formation \citep[e.g.,][]{carey98,carey00,johnstone03,pillai06,pillai15,pillai19,chen10,henning10,gomez11,bhavya13,kainulainen13,rosero14,shipman14,wang14,ragan15,schneider15,lin17,tafoya21,chen22,ngoc23,dewangan24x,bhadari25}.

Among its dense condensations, the G11P1 and G11P6 clumps are considered two of the most promising sites of ongoing high-mass star formation \citep{wang14}. Recent {\it JWST} and ALMA observations revealed a compact hub--filament system (HFS) toward G11P1, together with multiple converging gas streams that efficiently channel material into the central hub, providing compelling evidence for gravity-driven mass assembly \citep{bhadari25}.

\begin{figure*}
	\centering
	\includegraphics[width=0.7\textwidth]{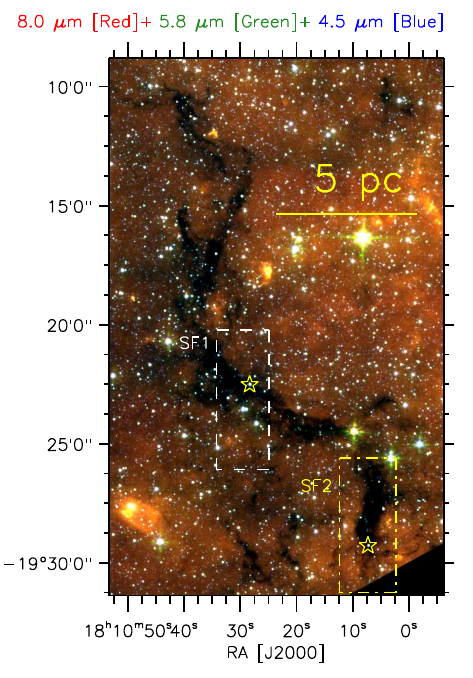}
	\caption{{\it Spitzer} three-color composite image of G11.11-0.12 IRDC (red: 8.0 $\mu$m, green: 5.8 $\mu$m, and blue: 4.5 $\mu$m). The white and yellow boxes highlight the FoV of {\it JWST}/NIRCam observations of SF1 and SF2 sub-regions, respectively. The star symbols marks the locations of the high-mass protostellar candidates (G11P1 and G11P6). The scale bar corresponds to 5 pc at a distance of 2.92 kpc. }
	\label{fg1}
\end{figure*}

Here we extend the analysis beyond the previously studied compact HFS by performing deep {\it JWST}/NIRCam photometry across the full observed fields toward G11P1 and G11P6 (Figure~\ref{fg1}). Our primary goal is to characterize the embedded stellar population and derive the stellar mass function down to the substellar regime down to hydrogen burning limits, i.e., 0.075 M$_\odot$ \citep{Chabrier_2003}.
%, reaching a mass sensitivity of $\sim$0.03 $M_\odot$. 
This provides one of the deepest investigations of the stellar population within a massive IRDC and enables a direct comparison between the embedded stellar mass distribution and theoretical expectations for clustered star formation.

The paper is organized as follows. Section~\ref{sec:data} describes the observations and data reduction, Section~\ref{sec:xxdata} presents the results, Section~\ref{sec:disc} discusses the implications, and Section~\ref{sec:summary} summarizes the main conclusions.

\section{Data and analysis} 
\label{sec:data}

The paper utillized \emph{JWST} Near-Infrared Camera \citep[NIRCam;][]{2005SPIE.5904....1R,2012SPIE.8442E..2NB} images in the F115W, F200W (resolution $\sim$0\rlap.{$''$}07; platescale $\sim$0\rlap.{$''$}031), F356W, and F444W (resolution $\sim$0\rlap.{$''$}17; platescale $\sim$0\rlap.{$''$}063) bands for SNAKE-FIELD-1/SF1 (toward G11P1) and SNAKE-FIELD-2/SF2 (toward G11P6) (Proposal ID: 1182; PI: Young, Erick T) from the Mikulski Archive for Space Telescopes (MAST; DOI: https://doi.org/doi:10.17909/08dt-2229). The total exposure time in each band is 4122.92 seconds. Further details on \emph{JWST} instrument performance are provided by \citet{rigby2023}.

We complemented the {\it JWST}/NIRCam data with the existing archival {\it Spitzer} data at 3.6 and 4.5 $\mu$m (resolution $\sim$2$''$), using the photometric magnitudes of point-like sources at these wavelengths from the {\it Spitzer} Galactic Legacy Infrared Mid-Plane Survey Extraordinaire \citep[GLIMPSE;][]{Benjamin_2003} GLIMPSE-I Spring '07 highly reliable catalog. In this selection, we considered only objects with a photometric error
of less than 0.2 mag in the selected Spitzer bands.
The photometric magnitudes of point-like sources in the $J$, $H$, and $K$ bands toward the target sub-regions SF1 and SF2 were obtained from the UKIRT Infrared Deep Sky Survey (UKIDSS)/Galactic Plane Survey (GPS) \citep{Lawrence_2007,Lucas_2008}. The UKIDSS data provide arcsecond scale spatial resolution and median depths of 5$\sigma$ of J $\sim$9.77 mag, H $\sim$19.0 mag, and K $\sim$18.05 mag \citep{Lawrence_2007, Hodgkin_2009}. This study  used the point source catalogue from the UKIDSS/GPS Data Release 11 Plus.

Figure~\ref{fg2} shows the {\it JWST}/NIRCam multi-wavelength (F115W, F200W, F356W, and F444W) images of the SF1 and SF2 subregions. In the F115W images of both subregions, the cloud appears to be less prominent, since the shorter-wavelength emission is strongly attenuated by dust extinction and therefore provides limited sensitivity to the deeply embedded structures within these IR-dark regions.
In the F200W images of these subregions, the IR-dark patches become increasingly prominent against the bright IR background, although only a limited number of sources are detected within these regions. At longer wavelengths, in the F356W and F444W images, the IR-dark structures are more clearly resolved, while a substantially larger number of sources become detectable within and around these regions.
These longer-wavelength observations are more effective at probing deeply embedded protostellar populations and tracing warm dust emission, leading to enhanced source detection and a stronger contrast of the IR-dark regions. 
%Therefore, the LW filters are appropriate choice to study the embedded young stellar population toward the SF1 and SF2 sub regions.

\subsection{Photometry of {\it JWST}/NIRCam images}

For photometry, we utilized the DOLPHOT software’s NIRCam module. DOLPHOT is an iteratively subtracted point-spread function (PSF) photometry tool optimized for crowd-field photometry \citep{Dolphin_2000,Dolphin_2016}. 
We employed the DOLPHOT routine for PSF photometry as per the instructions mentioned in the DOLPHOT NIRCam Manual using PyDOL\footnote{https://zenodo.org/records/17179163} package\citep{ck_avinash_2025_17179163}, a Python wrapper for DOLPHOT. We adopted the DOLPHOT parameters optimized with the Early Release Science program \citep{Weisz_2023,Weisz_2024}. 
%The Stage 3 F200W (i2d) drizzled image was used as the reference image for the photometry. 
The photometry was performed separately for the longer-wavelength (LW) filters (F356W and F444W) and the shorter-wavelength (SW) filters (F115W and F200W) since the target region is an IRDC and the number of detected sources varies with wavelength.  The photometry was performed on the CRF files across filters, simultaneously, with the Stage 3 (i2d) F356W and F200W drizzled images as reference images for LW and SW filters, respectively. To generate a clean stellar photometric catalog, we performed quality cuts on the DOLPHOT output photometry catalog as per \citet{Warfield_2023}. Speciﬁcally, we selected sources with Object Type $\leq$ 2, Crowding $\leq$ 0.2, Sharpness $\leq$ 0.01, Flag $\leq$ 3, and SNR $\geq$ 10. 
 
We note that the initial DOLPHOT output contained several spurious detections associated with diffraction spikes around bright sources. These detections were substantially reduced after applying the adopted photometric quality criteria, resulting in a cleaner catalogue dominated by genuine stellar sources (see Appendix \ref{sec:appendix_a}). Accordingly, two separate photometric catalogues were generated for each subregion: the SW catalogue (hereafter catalog-1), comprising sources detected in both F115W and F200W, and the LW catalogue (hereafter catalog-2), comprising sources detected in both F356W and F444W.

\begin{figure*}
	\centering
	\includegraphics[width=\textwidth]{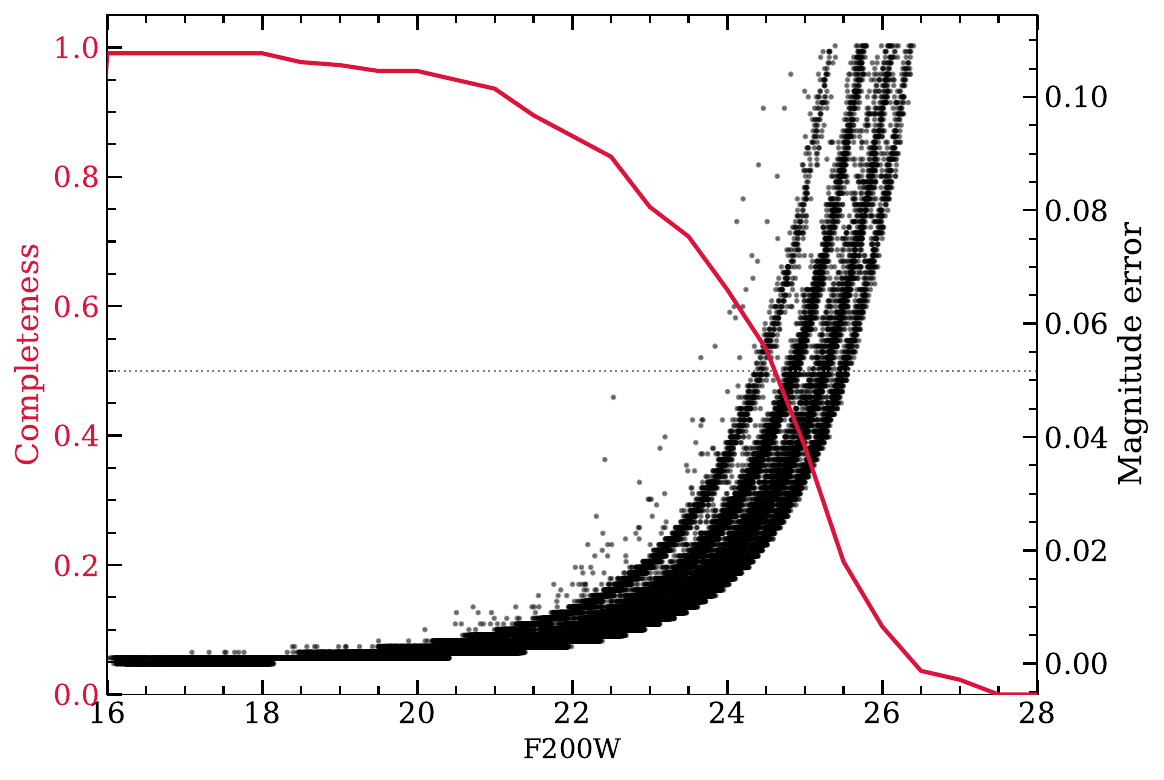}
	\caption{The panel shows the magnitude error (in black) as a function of DOLPHOT magnitude in F200W filter over the entire FoV of SF1. The red curve shows the completeness curve as function of magnitude. The horizontal dotted line shows the 50$\%$ completeness. }
	\label{fg3}
\end{figure*}

We additionally generated an F200W-only catalogue (hereafter catalog-3), containing sources detected in the F200W band. The catalog-3 is used to derive the stellar MF of the SF1 and SF2 regions. The photometric uncertainty as a function of F200W magnitude is shown in Figure~\ref{fg3}. For a signal-to-noise ratio of 10 (corresponding to a photometric uncertainty of $\sim$0.1 mag), the F200W photometry reaches a limiting magnitude of $\sim$26 mag. For the SF1 region, we identify 30,562 sources in the JWST/NIRCam SW channel after applying the quality cuts, compared to 3,618 sources in the UKIDSS catalogue within the same SF1 region. For SF2, the JWST/NIRCam quality-selected catalog contains 26,798 sources, while the corresponding UKIDSS selection toward SF2 region yields 2,435 sources. To quantify the detection completeness, we performed artificial star tests on the F200W images by injecting artificial stars across different magnitude bins and determining the fraction of stars recovered \citep[see also][for more details]{Sharma_2008}. 
The resulting completeness curve is presented in Figure~\ref{fg3}. The photometry is approximately 90\% complete down to 21 mag and 50\% complete at 25 mag in the F200W band. These completeness limits are adopted in the subsequent analysis of the stellar MF.
%
%
%The results of stellar photometry in F115W, F200W, F356W, and F444W ﬁlters are shown in blue, orange, green, and red colors respectively, in Figure~\ref{fg3} over the entire field of view (FoV).The errors are as defined in DOLPHOT, which include the detector noise, Poisson noise due to the source and background, and the error due to the PSF fitting process. As expected, the error increases at fainter magnitudes. For a given photometric error, the F115W image detects fainter stars than the other two filters. The limiting magnitudes in the F115W, F200W, F356W, and F444W filters toward SF1 are 27.4, 26.2, 24.8, and 23.7 mag, respectively. Toward SF2, the corresponding limiting magnitudes are 27.5, 26.2, 24.8, and 23.5 mag. The limiting magnitude varies over the FoV due to varying background brightness, effective total exposure time from dithering, and crowding in different parts of the image, which is the reason for the spread and multiple stripes in each filter. 
%

%We additionally performed photometry in the F200W band, and the resulting 

\section{Results}
\label{sec:xxdata}

%\subsection{Stellar population in the observed regions}
%\label{sec:JWST_cmd}

We employed a combination of color--magnitude diagrams (CMDs) and color--color diagrams (CCDs) constructed from our \textit{JWST}/NIRCam photometry to investigate the stellar populations toward the IRDC and the surrounding field. The distribution of sources in these diagrams provides a means of characterizing the stellar populations along the line of sight and identifying sources potentially associated with the molecular cloud.

\subsection{Photometric sensitivity and mass detection limits}
\label{sec:JWST_cmd}

\begin{figure*}
	\centering
	\includegraphics[width=18cm]{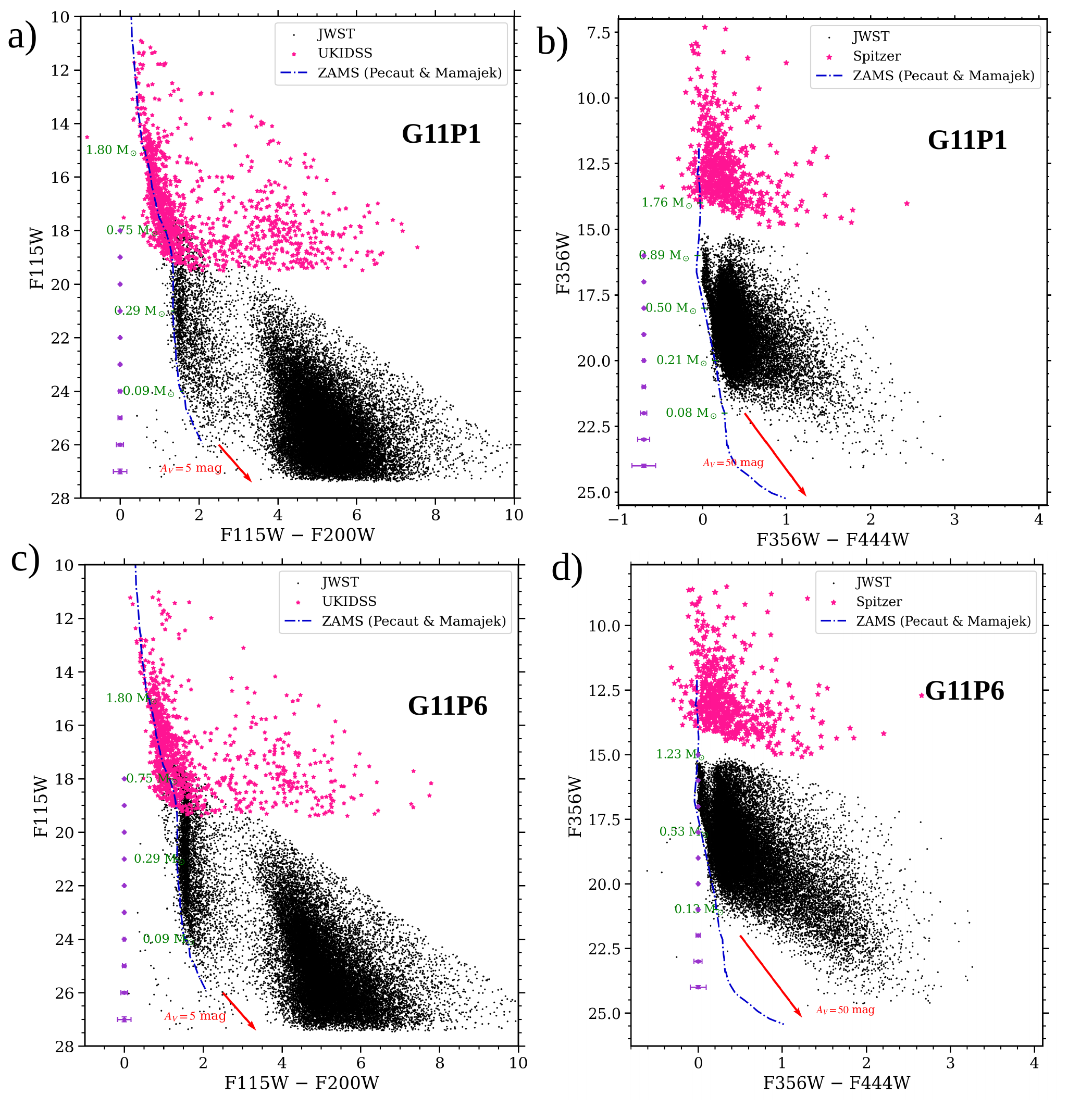}
	\caption{a) The panel shows the F115W versus F115W$-$F200W CMDs toward SF1. Sources highlighted in magenta represent point sources detected in the UKIDSS data toward SF1. b) The panel shows the F356W versus F356W$-$F444W CMDs toward SF1. Sources highlighted in magenta represent point sources detected in the {\it Spitzer}/IRAC data toward SF1. c) Same as panel (a) for the SF2 sub-region. d) Same as panel (b) for the SF2 sub-region. The ZAMS sequence of \citet{Pecaut_2013} is shown (in blue) in all panels. The error bars are shown in each panel as a function of magnitude. The reddening vector is shown (as a red arrow) in each panel using the extinction law by \citet{Indebetouw_2005}. }
	\label{fg4}
\end{figure*}

Figures~\ref{fg4}a and \ref{fg4}c present the {\it JWST}/NIRCam F115W versus F115W$-$F200W CMDs generated using catalog-1 for SF1 and SF2, respectively. The pink stars in both panels indicate the sources detected in the UKIDSS survey toward SF1 and SF2, respectively. The UKIDSS photometry reaches a limiting magnitude of J$\sim$19.5 mag, whereas our deep {\it JWST}/NIRCam observations extend to F115W$\sim$27 mag, providing an improvement of $\sim$7.5 mag in depth. %Despite the substantially greater depth of the {\it JWST} observations
%,a small number of sources detected in UKIDSS are absent from the NIRCam catalog because they are saturated in the deep NIRCam exposures and therefore do not have reliable photometry.

Figures~\ref{fg4}b and \ref{fg4}d show the {\it JWST}/NIRCam F356W versus F356W$-$F444W CMDs generated using catalog-2 for SF1 and SF2, respectively, with pink stars representing sources detected with {\it Spitzer}/IRAC. The {\it Spitzer}/IRAC data reach a limiting magnitude of [3.6]$\sim$15 mag, whereas the {\it JWST}/NIRCam LW observations extend to F356W$\sim$24 mag. A distinct gap between the {\it Spitzer} and {\it JWST} source distributions is evident in LW CMDs. This apparent gap is primarily a consequence of the saturation of bright {\it Spitzer} sources in the deep NIRCam exposures, resulting in their exclusion from the {\it JWST} photometric catalog.

%{\bf To assess the mass sensitivity of our observations, we used theoretical evolutionary sequences from \citet[][]{Pastrorelli_2019}(PARSEC) and \citet[][]{Baraffe_2015}(BHAC15) on the {\it JWST}/NIRCam SW and LW CMDs. The Zero-age main-sequence (ZAMS) reference locus in the colour–magnitude diagram is constructed by combining PARSEC isochrones at ages of 1, 10, and 100 Myr (log(age/yr) = 6, 7, and 8, respectively) with the BHAC15 evolutionary models. The combined model points were binned in F115W magnitude intervals of 0.25 mag, and the bluest point in each bin was selected to construct a single reference ZAMS locus in the F115W versus F115W-F200W CMD. For the mass calibration, the nearest model point in the two-dimensional CMD space was identified. At F115W magnitudes brighter than 22 mag, masses were estimated using the PARSEC models by averaging the masses obtained from the three adopted isochrones, whereas at fainter magnitudes, the BHAC15 model were used.}
%
We also overlaid the Zero-Age Main-Sequence (ZAMS) by \citet{Pecaut_2013} (see blue curve in Figure~\ref{fg4}). This ZAMS is scaled to the adopted distance of $2.92\pm0.30$ kpc \citep{urquhart18,Dewangan_2023}, while a foreground extinction of $A_{\rm V}=2.1$ mag, estimated from the three-dimensional dust-extinction map of \citet{Green_2018}, was applied to the SW ZAMS \citep{Indebetouw_2005}. This value represents the foreground extinction toward the IRDC and, when applied to the ZAMS, provides a good match to the observed MS population (see Figure~\ref{fg4}a and c), supporting the adopted foreground extinction and distance \citep[for more details, please refer][]{Phelps_1994,Sharma_2006}.
The resulting comparison indicates that the \emph{JWST} photometry probes the substellar regime, extending below the hydrogen-burning limit of $\sim$0.075 $M_\odot$.
% and approaching the deuterium-burning limit of $\sim$0.013 $M_\odot$. 
%These limits correspond approximately to the boundary between hydrogen-burning stars and brown dwarfs and between brown dwarfs and planetary-mass objects, respectively.

\subsection{Color-dependent spatial distribution of stellar populations}
\label{sec: cd population}
\begin{figure*}
	\centering
	\includegraphics[width=9cm]{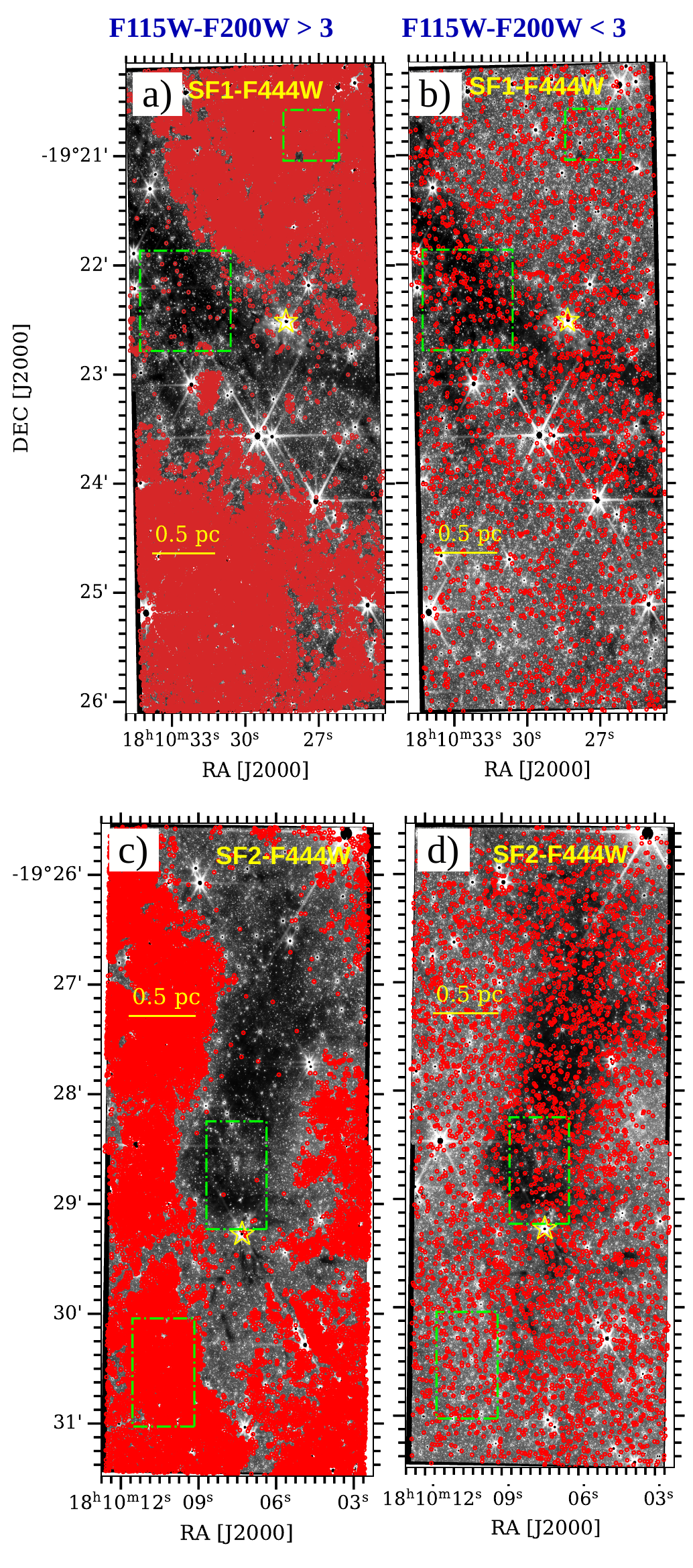}
	\caption{a) The panel shows the overlay of sources with F115W$-$F200W $>$ 3 (highlighted by open circles in red) on the {\it JWST}/NIRCam F444W image of SF1. b) The panel shows the overlay of sources with F115W$-$F200W $<$ 3 (highlighted in by open circles in red) on the {\it JWST}/NIRCam F444W image of SF1. 
    c) Same as panel (a) for the SF2 sub-region. d) Same as panel (b) for the SF2 sub-region. The scale bar corresponds to 0.5 pc at a distance of 2.92 kpc. }
	\label{fg5}
\end{figure*}

A clear color separation is evident in the stellar distributions of the {\it JWST}/NIRCam SW CMDs for both the SF1 and SF2 regions. To investigate the origin of this separation, we mapped the spatial distribution of the corresponding sources onto the {\it JWST}/NIRCam F444W images, as shown in Figure~\ref{fg5}. Sources with F115W$-$F200W $< 3$ (blue population) are distributed relatively uniformly across the observed fields (Figure~\ref{fg5}b and d), whereas sources with F115W$-$F200W $> 3$ (red population) are preferentially distributed outside the IR-dark regions of the molecular cloud (Figure~\ref{fg5}a and c).

The distinct spatial distributions of these two populations indicate that the color separation in the SW CMDs is primarily driven by the line-of-sight distribution of stars and the extinction produced by the molecular cloud. The blue population is likely dominated by foreground stars, while the (red population) located outside the IR-dark regions are consistent with background stars seen through comparatively lower-extinction sightlines.
In contrast, the IR-dark regions exhibit a noticeable deficit of sources with F115W$-$F200W $> 3$. This paucity of red sources suggests that the large column density of the IRDC effectively blocks the light from background stars, leaving only a small number of embedded sources detectable within the cloud.

Interestingly, no such color separation is observed in the {\it JWST}/NIRCam LW CMDs of either SF1 or SF2. This wavelength dependence indicates that the separation seen in the SW CMDs is primarily a consequence of extinction. The shorter-wavelength SW bands are much more sensitive to dust attenuation and therefore provide a clearer distinction between foreground and background stellar populations, whereas the reduced extinction at longer wavelengths results in a much less pronounced separation in the LW CMDs.

\subsection{Candidate low-mass and substellar sources in the IRDC}
\label{sec:res-planetary mass sources}

\begin{figure*}
	\centering
	\includegraphics[width=\textwidth]{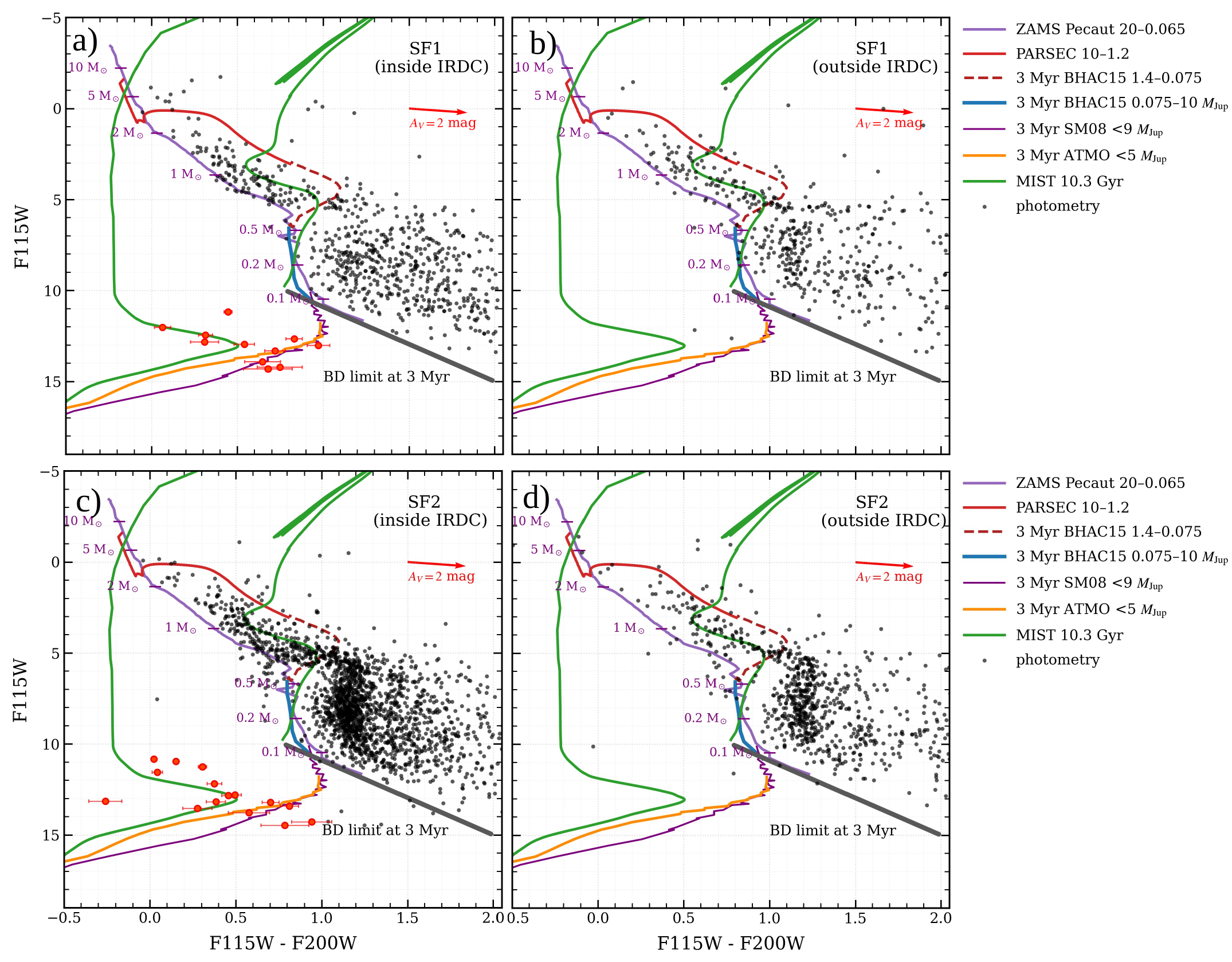}
	\caption{ The panels show the JWST/NIRCam F115W versus F115W$-$F200W color–magnitude diagrams (CMDs) of the SF1 and SF2 regions, located outside and within the IRDC, respectively. The observed photometry is compared with the ZAMS sequence of \citet{Pecaut_2013} (purple), PARSEC isochrones of \citet{Ngyen_2022} (red), 3 Myr BHAC15 evolutionary tracks of \citet{Baraffe_2015} (red and blue), 3 Myr Sonora Bobcat models of \citet{Marley_2021} (SM08; purple), ATMO models of \citet{Phillips_2020} (orange) for the substellar regime, and a 10.3 Gyr MIST isochrone of \citet{Choi_2026} (green). The grey line marks the approximate 3 Myr brown-dwarf (BD) limit.}
	\label{fg6}
\end{figure*}

Figure~\ref{fg6} presents the F115W versus F115W$-$F200W CMDs for the SF1 and SF2 regions, separately showing the stellar populations inside and outside the IRDCs, delineated by the red and green outlines, respectively, in Figure~\ref{fg2}. The IRDC boundaries were identified through visual inspection of the dark features in the F200W image and the corresponding high-extinction regions in the extinction maps. (see Figure~\ref{afg4}). In particular, the regions exhibiting enhanced extinction ($>$30 mag) and corresponding dark features in the F200W image were identified as the IRDCs, while the surrounding regions with comparatively lower extinction were selected as the outside-IRDC regions.
%The observed photometry has been corrected for the distance modulus (2.92~kpc) and for a foreground extinction of $A_V=2.1$~mag.
We find a sample of faint sources bluer to the ZAMS (see red points in  Figure~\ref{fg6}a and d)  toward both subregions within the IRDC boundary. To investigate the nature of the faint sources and their possible association with the IRDC, we compare their locations in the CMDs with several theoretical evolutionary sequences. To investigate the nature of these sources and their possible association with the IRDC, we compare their locations in the CMDs with theoretical evolutionary sequences spanning the stellar, substellar, and planetary-mass regimes (see Figure~\ref{fg6}). This comparison allows us to examine whether the faint sources are consistent with young low-mass objects or could instead represent an evolved field stellar population.

The comparison includes the ZAMS \citep[][]{Pecaut_2013}, 3~Myr stellar evolutionary tracks from PARSEC \citep[10--1.2~$M_\odot$;][]{Ngyen_2022}, BHAC15 \citep[1.4--0.01~$M_\odot$;][]{Baraffe_2015}, 3~Myr planetary-mass evolutionary models from Sonora Bobcat \citep{Marley_2021} and ATMO \citep{Phillips_2020}, which extend into the planetary-mass regime ($\lesssim5-9~M_{\rm Jup}$). We additionally overplot a 10.3~Gyr MIST stellar evolutionary track \citep{Choi_2026} to illustrate the expected locus of an evolved field stellar population. 
The choice of a 3~Myr age for the young stellar and substellar evolutionary sequences is motivated by the $\sim$Myr ages inferred for young stellar populations associated with IRDCs, including populations with estimated ages of $\sim$0.3--3~Myr \citep{Kumar_2007}. This age therefore provides a representative evolutionary timescale for the young population expected to be associated with the G11 cloud.

%likely dicussion
Several faint sources lie below the stellar evolutionary sequences and extend into the planetary-mass regime predicted by the 3~Myr Sonora Bobcat and ATMO models. These sources are therefore identified as candidate very-low-mass and planetary-mass objects. A comparison of the CMDs for sources inside and outside the IRDC reveals an apparent excess of faint sources within the IRDC (highlighted by red points in Figure~\ref{fg6}) relative to the surrounding control field, particularly in the low-luminosity region occupied by the young stellar and substellar evolutionary models. The presence of this excess suggests that a fraction of these faint sources may be physically associated with the IRDC rather than representing unrelated foreground or background field stars.

\subsection{The K-band luminosity function}
\label{sec: klf}
\begin{figure*}
	\centering
	\includegraphics[width=18cm]{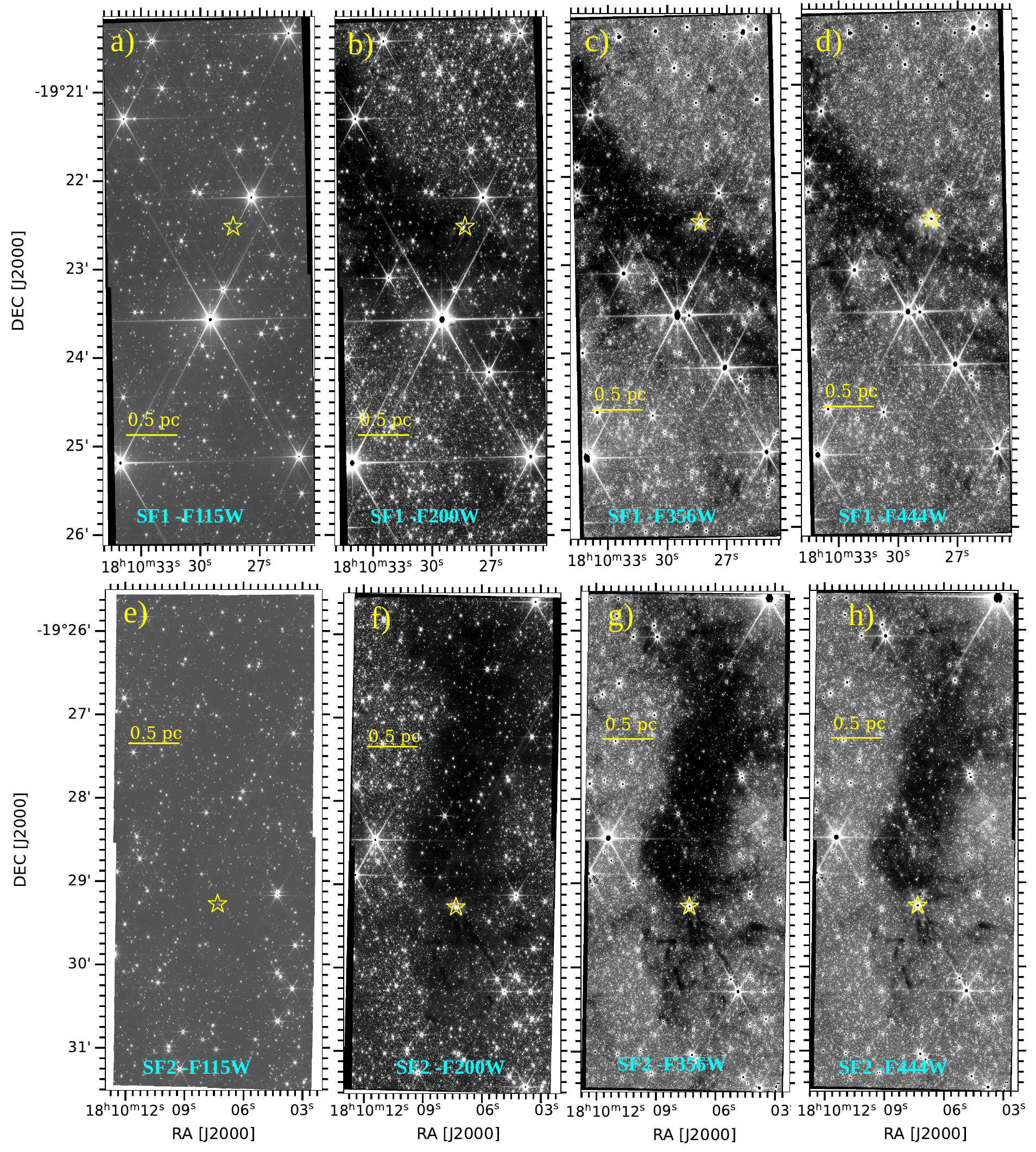}
	\caption{The top row (panels a--d) shows the {\it JWST}/NIRCam images (F115W, F200W, F356W, and F444W) toward the SF1 sub-region (see white dashed box in Figure~\ref{fg1}). The bottom row  (panels e--h) shows the {\it JWST}/NIRCam images (F115W, F200W, F356W, and F444W) toward the SF2 sub-region (see yellow dot-dashed box in Figure~\ref{fg1}). The scale bar in each panel corresponds to 0.5 pc at a distance of 2.92 kpc.}
    \label{fg2}
\end{figure*}

%We generate the K-band luminosity function (KLF) of the stellar population within the infrared-dark region SF1  and SF2. 
We use the F200W photometry (catalog-3) to generate the K-band luminosity function (KLF) of the stellar population within the infrared-dark region SF1  and SF2. Here, the KLF represents the distribution of source counts as a function of F200W magnitude, rather than luminosity in physical units. To derive the intrinsic KLF of the embedded population, we first need to account for and remove contamination from foreground and background field stars present along the line of sight (LOS). 
% Besan\c{c}on
We use the control field, located outside the IRDC (green boundaries in Figure~\ref{fg2}), to estimate the foreground and background field-star contamination. However, since this region does not experience the additional extinction associated with the IRDC, its observed stellar population cannot be directly used to estimate the contamination toward the cloud. In particular, the IRDC attenuates background stars, while foreground stars remain unaffected by the cloud extinction. We therefore use the Besançon Galactic stellar population synthesis model \citep{Robin_2003} to account for this difference in the expected stellar number densities along the two lines of sight \citep{Sharma_2007,Pandey_2008}.

\begin{figure*}
	\centering
	\includegraphics[width=\textwidth]{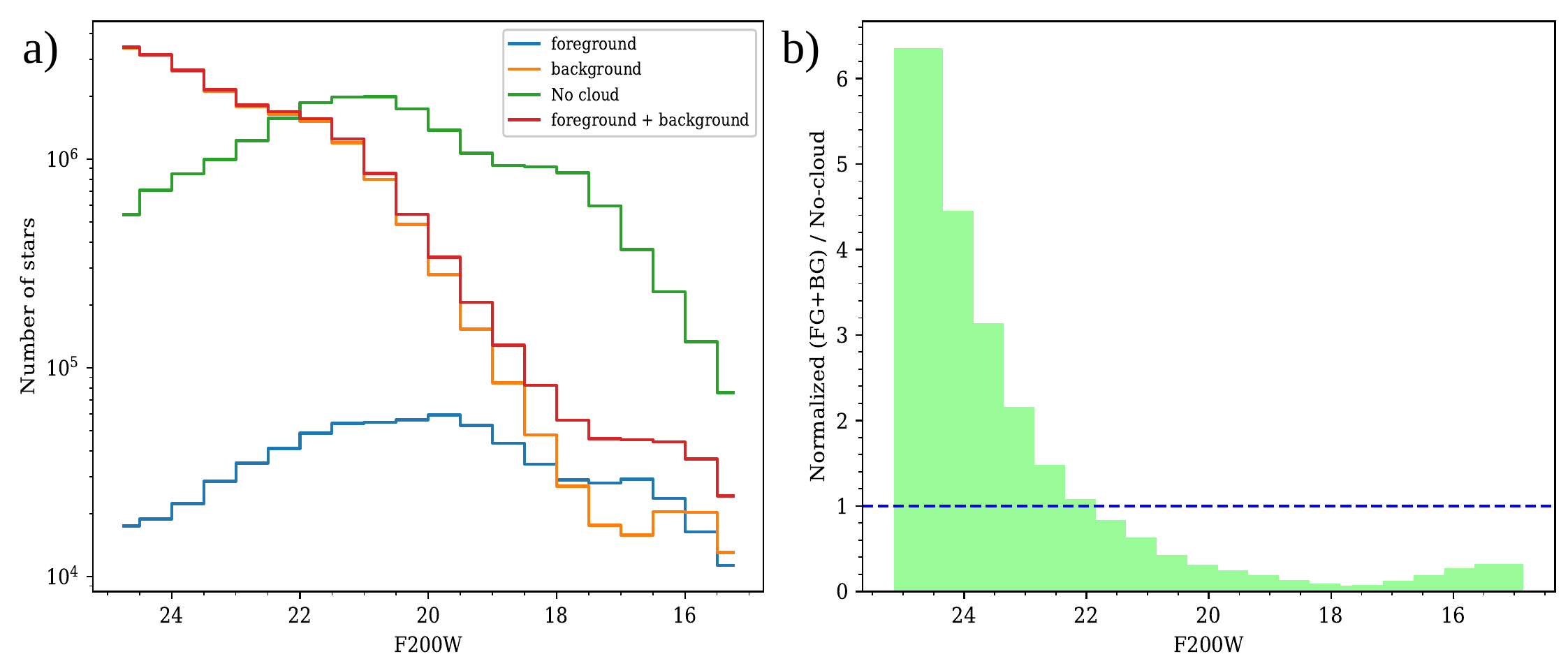}
	\caption{a) The panel shows KLFs of simulated stellar populations from the Besan\c{c}on model \citep{Robin_2003}, showing the contributions from foreground stars (blue), background stars (orange), the no-cloud scenario (green), and the combined foreground and background populations (red). b) Ratio of simulated KLFs, (FG+BG)/no-cloud, derived from the Besan\c{c}on model.}
	\label{fg7}
\end{figure*}

%We use the Besan\c{c}on model of Galactic stellar population synthesis \citep{Robin_2003} to simulate the field star population along the LOS.
To estimate the foreground and background contributions, we simulate stars at distances $d<2.92$ kpc and $d>2.92$ kpc, respectively, adopting the corresponding extinction values of $A_{\rm V}=20$ and 40 mag (Figure~\ref{afg3}). We also generate a model KLF without cloud extinction. The ratio of the combined foreground and background KLF to the no-cloud KLF, $(\mathrm{FG}+\mathrm{BG})/\mathrm{no\ cloud}$, provides a magnitude-dependent correction factor for the expected field-star population toward the IRDC relative to the unobscured control field. This correction factor, shown in Figure~\ref{fg7}b, is applied to the observed control-field KLF to estimate the field-star contamination toward the IRDC.
%
%To estimate the contribution of foreground stars to the observed KLF, we introduce a foreground extinction of $A_{\rm V}=20$ mag (Figure~\ref{afg3}) and select stars located at distances $d < 2.92$ kpc, corresponding to the stellar population in front of the IRDCs. To estimate the contribution of background stars, following the sensitivity of current photometry, we introduce the cloud extinction of $A_{\rm V}=40$ mag and select stars located at distances $d > 2.92$ kpc, representing the stellar population behind the IRDCs.
%For comparison, we also generate a KLF by running the Besan\c{c}on model without including any cloud extinction. The three simulated KLFs, corresponding to the foreground (FG), background (BG), and no-cloud, are shown in Figure~\ref{fg7}a (blue, orange, and green curves). To estimate the contribution of contaminating field stars, we calculate the ratio of the combined foreground and background KLF to the no-cloud KLF, i.e., $(\mathrm{FG}+\mathrm{BG})/\mathrm{no\ cloud}$. 
This ratio represents the correction factor that accounts for the change in the expected stellar number density due to the additional extinction toward the IRDC relative to the control-field. We apply this correction factor to the observed KLF of the control field to estimate the FG+BG contamination toward the IRDCs \citep{Sharma_2007,Pandey_2008}.

\begin{figure*}
	\centering
	\includegraphics[width=\textwidth]{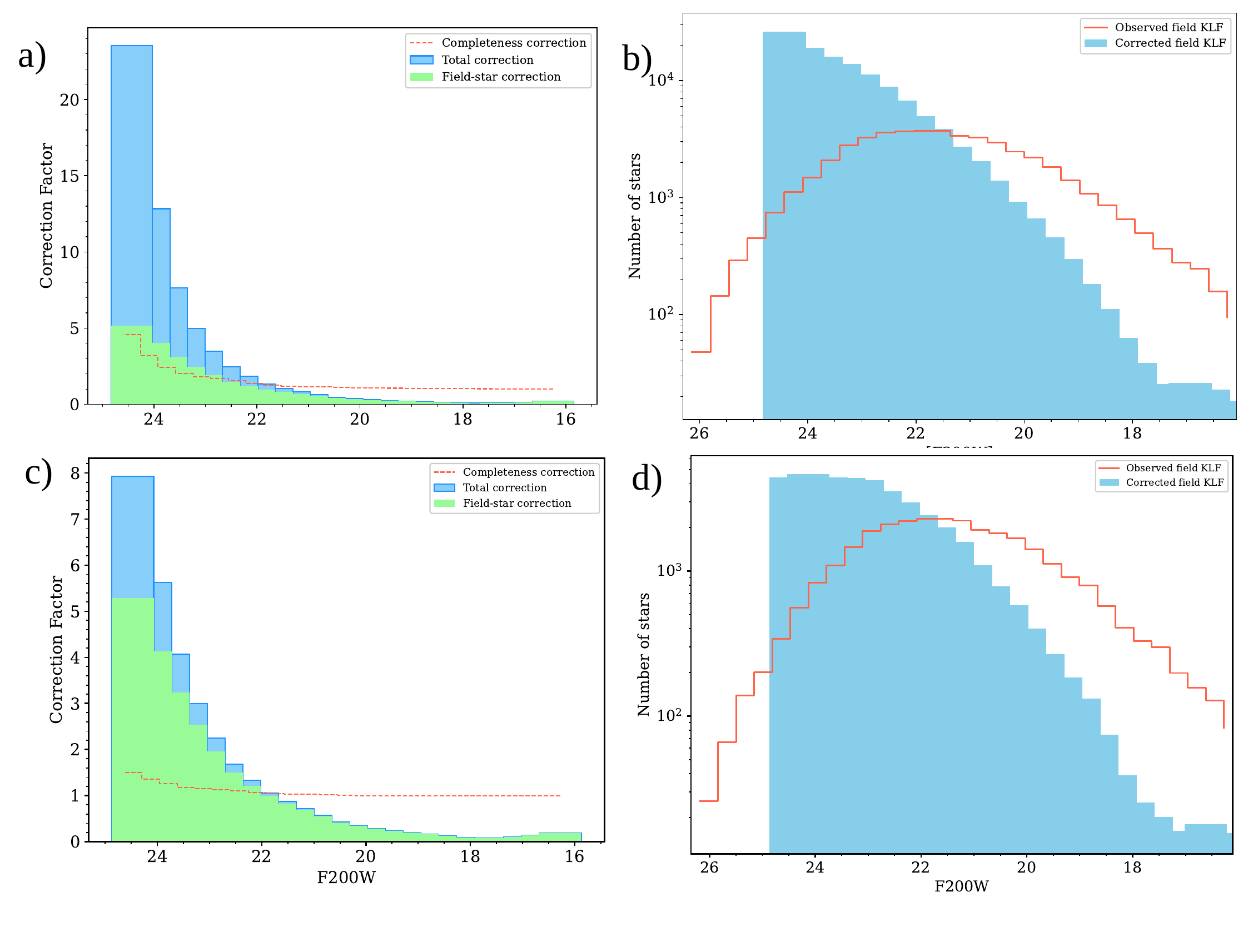}
	\caption{a) The panel shows the histogram distributions of the simulated KLF ratio, (FG+BG)/no-cloud (blue), the completeness correction factor (orange), and their combined correction factor (green) toward SF1. b)Histogram distributions of the control-field KLF (orange) and its corresponding corrected KLF (blue) toward SF1. c) Same as panel (a), but for SF2. d) Same as panel (b), but for SF2.}
	\label{fg8}
\end{figure*}

The computed correction factor as a function of the F200W magnitude is shown in Figure~\ref{fg7}b. The factor increases steeply beyond F200W $\sim$22 mag, indicating a rapidly increasing contribution of contaminating field stars at fainter magnitudes. We apply this ratio to the KLF of the field-star population extracted from a nearby control field located outside the infrared-dark region of the cloud. Before applying the correction, we account for the photometric incompleteness of the control-field data. To account for extinction-dependent incompleteness, we performed artificial-star tests separately for the on-cloud (IRDC) and off-cloud (control-field) regions and derived their respective completeness correction factors \citep{Sharma_2007,Pandey_2008}. The completeness correction factor is defined as the inverse of the completeness fraction, i.e., $1/C$. As shown in Figure~\ref{fg8}a, the correction factor remains close to unity over most of the magnitude range and increases beyond $\sim$21 mag as the photometry becomes progressively incomplete toward the detection limit of the JWST observations. The completeness correction factor is first applied to the field-star contamination ratio, with a 50$\%$ completeness cutoff adopted to ensure reliable source statistics. The corrected ratio is then used to statistically subtract the field-star contribution from the KLF of the control field. The resulting KLFs are shown in Figure~\ref{fg8}b. The observed (uncorrected) KLF exhibits a peak at F200W $\sim$20 mag, whereas the completeness- and field-star-corrected KLF peaks at F200W $\sim$22 mag. 

\begin{figure*}
	\centering
	\includegraphics[width=\textwidth]{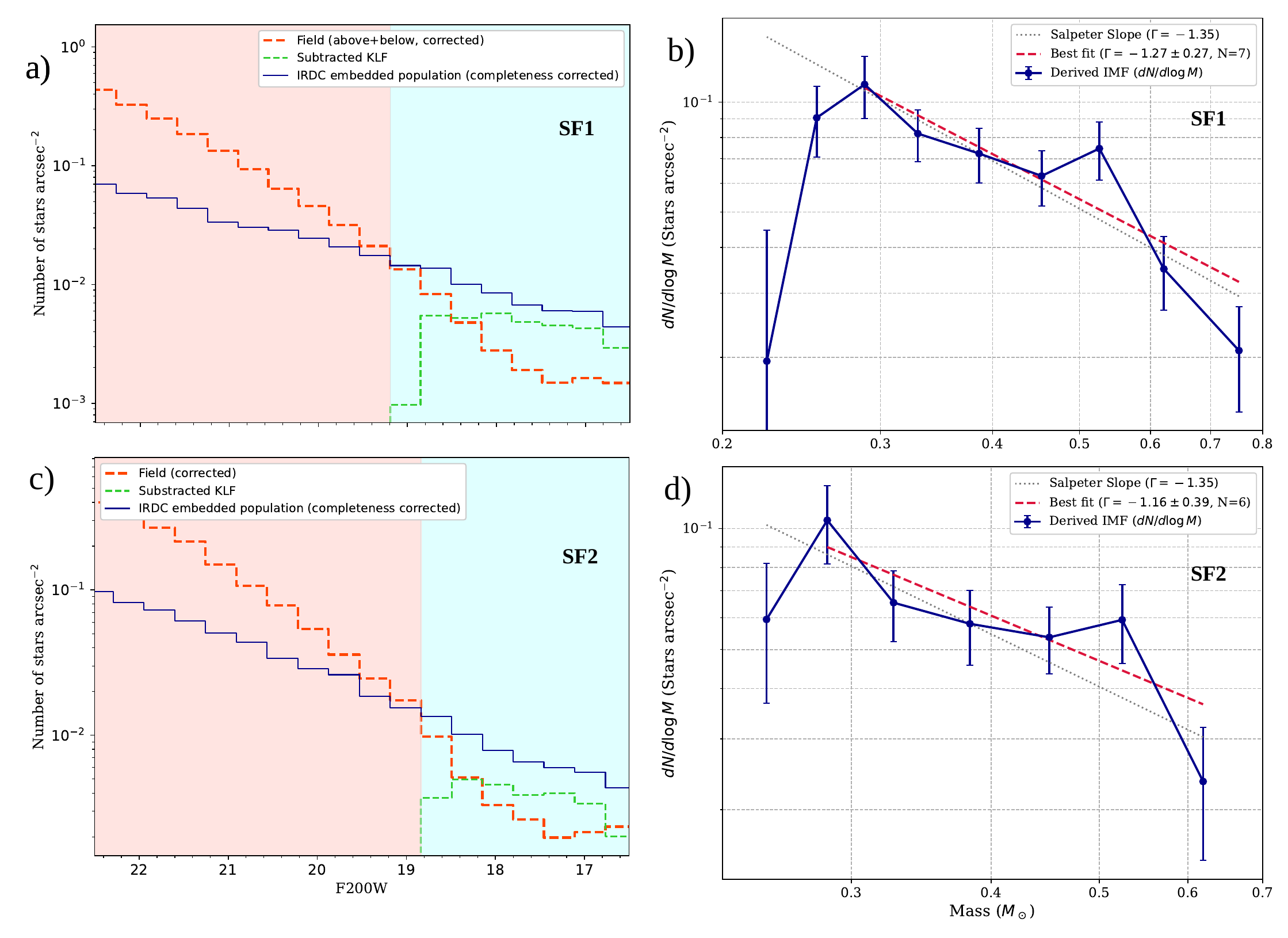}
	\caption{ Panels (a) and (c) show the KLFs of the field-star population (orange), the embedded stellar population (blue), and the corrected embedded stellar population (green). 
	The blue shaded region in both panels indicates the magnitude range over which the IMF is reliably constrained, whereas the red shaded region marks the regime dominated by field-star contamination.
	Panels (b) and (d) show the Mass function of the stellar population in the IR-dark region of SF1 and SF2, respectively. The red solid line represents the best-fit power-law to the observed mass function, while the gray dashed line indicates the reference Salpeter slope \citep{Salpeter_1995}.}
	\label{fg9}
\end{figure*}

To derive the KLF of the embedded stellar population, we selected all stars located within the infrared-dark region (see the area outlined by green in Figure~\ref{fg2}). The completeness-corrected KLF of this region is shown by the blue curve in Figure~\ref{fg9}a and c. The completeness-corrected KLF of the control field is shown by the orange curve. Both KLFs are normalized by their respective areas to account for the different sky coverage. Finally, the intrinsic KLF of the embedded population is obtained by statistically subtracting the area-normalized control-field KLF from the KLF of the infrared-dark region (see green histogram in Figure~\ref{afg3}).
The intrinsic KLF of the embedded population declines sharply beyond F200W $\sim$18.8 mag and becomes negative at fainter magnitudes. As shown in Figure~\ref{fg9}, the field-star contribution dominates the observed source counts beyond this limit, resulting in an over-subtraction of the control-field KLF. Consequently, the intrinsic KLF cannot be reliably determined at magnitudes fainter than F200W $\sim$18.4 mag, and we therefore restrict our analysis to brighter sources.

\subsection{Initial mass function (IMF)}
\label{sec:imf}
The intrinsic KLF of the embedded population is used to derive the stellar MF. 
%For this purpose, the observed F200W magnitudes are converted to absolute magnitudes by adopting the distance to SF1 and correcting for the line-of-sight extinction toward the cloud. 
%We adopt a visual extinction of $A_{\rm V}=2.1$ mag, This extinction correction is then applied to convert the observed F200W magnitudes into absolute magnitudes of the stars. 
%The completeness- and field-corrected KLF was converted into the stellar MF by transforming the F200W luminosity bins into stellar mass bins using theoretical isochrones {\bf(see Section~\ref{sec:JWST_cmd})}.
%{\bf The observed F200W magnitudes were first corrected for the adopted distance modulus of SF1 ($d=2.92$ kpc) and the line-of-sight extinction ($A_{\rm V}=2.1$ mag; Section~\ref{sec:JWST_cmd}). The extinction in the F200W band was estimated assuming the NIR extinction law, with $A_{\rm F200W}=0.112\times A_{\rm V}$ \citep{Indebetouw_2005}. The region exhibits significant differential reddening, causing individual stars to experience different levels of extinction depending on their locations along the line of sight. Hence, we adopt a foreground extinction value to provide a minimum extinction correction required for the entire stellar population. The resulting extinction-corrected magnitudes were converted to the the corresponding stellar masses using the theoretical mass--luminosity relation by \citet{Pecaut_2013} .}
The edges of each magnitude bin were converted into stellar masses using linear interpolation of the mass--luminosity relation from \citet{Pecaut_2013}, after correcting for the adopted distance and foreground extinction. This procedure defines the corresponding stellar mass interval, $\Delta M$, for each KLF bin.
The number of embedded sources in each luminosity bin was subsequently converted into the mass function, $dN/dM$, by dividing the background-subtracted source counts by the corresponding mass interval. Since the IMF is conventionally expressed in logarithmic mass intervals, we further computed \citep{Salpeter_1995,Kroupa_2001,Chabrier_2003}
\begin{equation}
\frac{dN}{d\log M} = \frac{N}{\Delta \log M},
\end{equation}
where $\Delta \log M$ is the logarithmic width of each mass bin. The uncertainty in the IMF was estimated by propagating the Poisson uncertainties of the completeness-corrected and field-subtracted KLF. The IMF slope ($\Gamma$) was determined by performing a weighted linear least-squares fit to the relation between $\log(dN/d\log M)$ and $\log(M/M_\odot)$ over the mass range unaffected by incompleteness. The weights were assigned as the inverse squared uncertainties in $\log(dN/d\log M)$.

%The weights were taken as the inverse squared uncertainties in $\log(dN/d\log M)$, allowing a direct comparison with the canonical Salpeter IMF, for which $\Gamma=-1.35$ \citep{Salpeter_1995}.
%

Figure~\ref{fg9}b and d shows the MF derived for both regions. 
Although our photometry remains reliable at lower masses, the field-subtracted mass function shows an apparent decline below $\sim$0.3~$M_\odot$, with the lowest data point corresponding to $\sim$0.2~$M_\odot$. We fitted the IMF using a broken power-law function, which yields a characteristic turnover mass of 0.30 $\pm$ 0.06~$M_\odot$.  
The mass functions derived for SF1 and SF2 show broadly similar behaviour, with a turnover at  $\sim$0.3$\pm$0.06~$M_\odot$. For SF1, a linear fit to the approximately linear portion of the mass function over the mass range $0.3 \lesssim M/M_{\odot} \lesssim 0.8$ yields a best-fit slope of $\Gamma=-1.27\pm0.27$. A similar fit to the corresponding linear portion of the SF2 mass function yields a slope of $\Gamma=-1.19\pm0.39$.
Here, $\Gamma$ is defined through $dN/d\log M\propto M^\Gamma$.

\section{Discussion}
\label{sec:disc}

\subsection{The stellar mass function}
\label{sec:imf_discussion}
%The mass functions derived for SF1 and SF2 show broadly similar behaviour, with a turnover at  $\sim$0.3$\pm$0.06~$M_\odot$. For SF1, a linear fit to the approximately linear portion of the mass function over the mass range $0.3 \lesssim M/M_{\odot} \lesssim 0.8$ yields a best-fit slope of %$\Gamma=-1.27\pm0.27$. A similar fit to the corresponding linear portion of the SF2 mass function %yields a slope of $\Gamma=-1.19\pm0.39$.
%after accounting for a foreground extinction of $A_{\rm V}=2.1$ mag (Section~\ref{sec:imf}). 
%Here, $\Gamma$ is defined through $dN/d\log M\propto M^\Gamma$. 

The derived slope toward SF1 and SF2, is consistent within the uncertainties with the canonical Salpeter value of $\Gamma=-1.35$  \citep{Salpeter_1995,Offner_2014,Mathew_2021,Luhman_2026}, with an apparent turnover near $\sim$0.3$\pm$0.06~$M_\odot$ \citep{Kroupa_2001}. 
%Thus, over the mass interval accessible to the present analysis, the stellar population toward SF1 does not show a significant departure from a Salpeter-like IMF.
%The apparent turnover near $\sim$0.3~$M_\odot$ is interesting because the photometry itself remains sensitive to sources at lower inferred masses. It therefore cannot simply be identified with the nominal photometric detection limit. 
%This observed turnover occurs in a regime where field subtraction becomes increasingly uncertain. The intrinsic KLF of the IR-dark region declines rapidly at faint magnitudes and becomes negative after statistical subtraction of the control-field population, indicating that the contaminating field population dominates the observed source counts at the faint end. This over-subtraction provides an important limitation on the interpretation of the lowest-mass bins of the mass function.
%
A physical interpretation of the turnover is that the production of very-low-mass stars decreases toward the lowest masses relative to the population around a few tenths of a solar mass. For comparison, the canonical Kroupa IMF \citep{Kroupa_2001} is described by a broken power law, with a shallower slope at low masses and a steeper slope at higher masses. The Kroupa IMF has \(\Gamma\approx-0.3\) below \(0.5~M_\odot\) and \(\Gamma\approx-1.3\) above this mass. The measured slope for SF1 and SF2, is consistent with the Kroupa value in the higher-mass regime, as well as with the Salpeter slope. However, since the IMF slope is constrained over \(0.3\lesssim M/M_\odot\lesssim0.8\), this single power-law fit spans the characteristic break in the Kroupa IMF.
%damian et al.2021 discussion
The characteristic mass derived in this study is also consistent with those reported for young Galactic clusters. \citep{Damian_2021} investigated the IMF of nine young clusters (ages $<$5 Myr) under a range of environmental conditions and obtained a mean characteristic mass of $0.32\pm0.02~M_\odot$ from lognormal fits to their mass functions. This value is consistent with the turnover mass of $0.3\pm0.06~M_\odot$ derived for more embedded regions i.e., SF1 and SF2, suggesting a broadly similar characteristic mass for the stellar populations in these young clusters and the IR-dark G11.11$-$0.12 filament. 
%Despite differences in their evolutionary stages and observational approaches, this agreement indicates that the characteristic mass in G11.11$-$0.12 is comparable to that found in other young Galactic star-forming regions.
%Therefore, the present results do not independently establish whether the SF1 mass function follows the low-mass flattening predicted by Kroupa; the apparent turnover near \(0.3~M_\odot\) requires cautious interpretation given the uncertainties associated with field subtraction at the faint end.

The derived slope can be compared with recent \textit{JWST}-based studies of young and embedded stellar populations. Deep \textit{JWST}/NIRCam and MIRI observations of two very young ($\sim$0.1 Myr) clusters in Digel Cloud 2 identified members down to $\sim0.02~M_\odot$ and reported characteristic masses as low as $\sim$0.03~$M_\odot$, substantially below the canonical IMF peak near $\sim0.2$--$0.3~M_\odot$. A subsequent \textit{JWST}/NIRCam study of the embedded cluster S284-EC1 toward Sh2-284, conducted as part of the LZ-STAR survey, provides another comparison for the IMF in a young embedded environment \citep{Andersen_2026}. The broadly Salpeter-like slopes reported in these studies are comparable to our value for SF1. However, the difference in the characteristic mass or turnover between SF1 and some of these young clusters should be interpreted cautiously because the location of the turnover is sensitive to age, extinction, completeness, membership selection, and the adopted evolutionary models.

The stellar IMF can also be compared with the CMFs measured in IRDCs and massive protoclusters. Several ALMA studies of massive star-forming regions, including G28.37+0.07, G286.21+0.17, the ALMA-IMF sample, and W43-MM2/MM3, have reported CMF slopes that are generally shallower than the canonical Salpeter slope, with values of $\sim$0.7-1.25, and an even more top-heavy CMF has been reported for W43-MM2/MM3 \citep{Kong_2019,Cheng_2018,Pouteau_2022,Louvet_2024}. The difference between the CMF and IMF suggests that the transformation from dense cores to stars cannot necessarily be described by a simple mass-independent mapping. Continued accretion, fragmentation and subfragmentation, dynamical interactions, and variations in the core-to-star formation efficiency can modify the mass distribution between the core and stellar stages. The Salpeter-like IMF measured toward SF1, despite its highly embedded nature, therefore does not simply reproduce the relatively shallow CMFs reported in several massive star-forming environments. This may indicate that significant evolution of the core population occurs between the core and stellar stages, although a direct comparison is limited by differences in observational tracers, spatial scales, completeness, mass-estimation techniques, uncertainties, etc.

%The inferred stellar masses are also subject to systematic uncertainties associated with the adopted distance, extinction, stellar age, evolutionary models, and mass--luminosity relation. These effects can shift individual sources between mass bins and modify both the apparent turnover and the derived IMF slope. The quoted uncertainty of $\pm0.27$ represents the propagated statistical uncertainty associated with the completeness-corrected and field-subtracted mass function and does not include these systematic effects. The measured slope should therefore be regarded as a statistical characterization of the observed mass distribution over the fitted interval.

\subsection{Very-low-mass and planetary-mass candidates}
\label{sec:planetary_discussion}

%The depth of the \textit{JWST}/NIRCam observations allows us to investigate a population extending far below the mass range over which the IMF can be robustly measured. Several faint sources lie below the stellar evolutionary sequences in the CMDs and extend into the planetary-mass regime ($\sim$5-7 M$_{jup}$) predicted by the 3 Myr Sonora Bobcat and ATMO models (see red points Figure~\ref{fg6} and d). These sources are therefore identified as candidate very-low-mass and planetary-mass objects.

Recent JWST observations have demonstrated the capability of deep NIR photometry to probe the substellar and planetary-mass regimes in young star-forming regions. NIRCam observations of the Orion Nebula and Trapezium Cluster have identified candidate objects with inferred masses extending to $\sim$0.6--2 $M_{\rm Jup}$ \citep{Luhman_2024}, although the membership of the faintest sources remains subject to contamination from background objects. In IC~348, combined NIRCam photometry and NIRSpec spectroscopy have identified young substellar members with inferred masses as low as $\sim$2--4 $M_{\rm Jup}$ \citep{Luhman_2024b,Luhman_2025}, providing spectroscopic support for the presence of planetary-mass objects in young clusters. Similar JWST studies of NGC~1333 and NGC~2024 have identified very-low-mass members and candidates down to a few $M_{\rm Jup}$ \citep{Langeveld_2024,Luhman_2026}. These studies demonstrate that JWST photometry can probe well below the hydrogen-burning limit and into the planetary-mass regime, while also highlighting the importance of extinction, completeness, contamination, and independent membership confirmation when assigning masses to the faintest sources. In this context, our identification of sources with inferred masses of $\sim$5--9 $M_{\rm Jup}$ toward SF1 and SF2 (~\ref{sec:res-planetary mass sources}) extends the application of JWST photometry to the planetary-mass regime in a highly extincted IR-dark environment.
The effect of interstellar extinction is particularly important in this highly extincted environment, as it can shift sources towards fainter magnitudes and redder colours, thereby affecting their inferred masses. The extinction vector in Figure~\ref{fg6} illustrates this effect. We also visually inspected the candidate sources in all four JWST/NIRCam filters. These sources are detected in F115W and F200W, but have no corresponding detections in F356W and F444W. Their appearance in the detection bands was examined to check for possible image artefacts and contamination from nearby sources.

The apparent excess of faint sources inside the IRDC relative to the surrounding control field provides additional evidence that at least a fraction of these sources may be associated with SF1 and SF2. This excess is particularly apparent in the low-luminosity region occupied by the young stellar and substellar evolutionary sequences. The result is therefore consistent with the presence of a genuine very-low-mass population associated with the cloud. However, the nature and membership of individual sources cannot be established from broad-band photometry alone. Medium-band photometry could provide additional constraints on their spectral properties, while spectroscopic observations would be essential for characterizing these sources and assessing their youth and membership.

An important alternative explanation is contamination by intrinsically faint field objects. In particular, evolved low-mass stars and white dwarfs can occupy regions of the CMD that overlap with the locations of young very-low-mass and planetary-mass objects. Although an old population is not expected to be physically associated with a $\lesssim3$ Myr IRDC population, old field stars projected along the line of sight can contribute to the observed source counts. The apparent excess toward the IRDC makes a genuine young population plausible, but it does not by itself exclude such contamination.

The inferred planetary masses are also strongly dependent on the assumed age. We adopted 3 Myr as a representative age for the young stellar population associated with the IRDC. At these ages, the luminosities of very-low-mass objects evolve rapidly, and consequently the inferred mass of a faint source can change substantially for a different assumed age. Additional uncertainties arise from the adopted distance and evolutionary models, as well as from extinction corrections. The planetary-mass values should therefore be regarded as model-dependent estimates, and the sources are more appropriately described as candidate planetary-mass objects rather than confirmed planetary-mass members.

\section{Summary and Conclusions}
\label{sec:summary}

We present a deep \textit{JWST}/NIRCam observations of the  SF1 and SF2 subregions in the IRDC G11.11$-$0.12. The primary aim of this study is to characterize the embedded low-mass stellar population and investigate the IMF at substellar masses in a highly obscured star-forming environment. The main results are summarized as follows.

\begin{enumerate}

\item The \textit{JWST}/NIRCam observations reach F115W $\sim$27 mag and F356W $\sim$24 mag, improving the sensitivity by $\sim$7.5 mag over UKIDSS and by nearly an order of magnitude over \textit{Spitzer}/IRAC. This enhanced sensitivity reveals the substellar regime and approaches the planetary-mass regime under the adopted 3 Myr evolutionary models.

\item The short-wavelength CMDs reveal a clear separation between foreground and background stellar populations. The bluer sources are distributed uniformly across the field and are consistent with foreground stars, while redder sources are preferentially detected outside the IR-dark regions. The deficit of redder sources within the IRDC demonstrates the strong extinction produced by the IRDC.

\item The NIR/MIR CMDs are used to estimate individual stellar extinctions and construct extinction maps spanning a range of $A_{\rm V}\sim$20--140 mag. The resolved stellar distribution thus demonstrates that the low-mass population is embedded within a highly inhomogeneous molecular environment.

%\item We have derived the $N({\rm H}_2)$ distribution from the extinction maps and have estimated gas masses of $\sim8.2\times10^3$ and $\sim8.6\times10^3~M_\odot$ toward SF1 and SF2, respectively, consistent in order of magnitude with previous dust-continuum-based estimates.

%, although they likely underestimate the total cloud mass because the highest-extinction regions lack detectable background stars.

\item After correcting for photometric incompleteness and statistically subtracting field-star contamination, the mass function over $0.2$--$0.8~M_\odot$ shows a turnover at  $\sim$0.3$\pm$0.06~$M_\odot$ and a slope of $\Gamma=-1.23\pm0.23$, consistent with the Salpeter value. Together, these results indicate that the low-mass population in SF1 and SF2 broadly follows the characteristic IMF shape observed in young clusters and associations.

\item We identify an excess population of faint sources within the IRDC extending into the planetary-mass regime predicted by 3 Myr evolutionary models. These sources are promising candidates for very-low-mass and planetary-mass members, although their membership and masses cannot be reliably established from photometry alone.%, given contamination by evolved field stars and uncertainties in extinction, age, and evolutionary models.

\end{enumerate}

Overall, the \textit{JWST} observations of two subregions in G11.11$-$0.12 reveal a low-mass population with an IMF turnover near $\sim$0.3~$M_\odot$ and a Salpeter-consistent slope, despite its highly obscured and heterogeneous environment. %These results provide a basis for testing the continuity of the stellar and substellar mass distribution from deeply embedded IRDCs to more evolved star-forming regions.
G11.11$-$0.12 therefore provides an important testbed for probing the stellar-to-substellar mass distribution in deeply embedded IRDCs.

\section{Acknowledgements}

We thank the anonymous referee for providing valuable comments and suggestions that improved the scientific content of this paper. The research work at Physical Research Laboratory is funded by the Department of Space, Government of India. We acknowledge the use of Param Vikram-1000 HPC facility at Physical Research Laboratory, Ahmedabad, for performing the photometry presented in this paper. ORJ gratefully acknowledges PRL for a Ph.D. research fellowship. AKM acknowledges support from JSPS KAKENHI Grant Number JP26KF0052. This work is based, in part, on observations made with the Spitzer Space Telescope, which is operated by the Jet Propulsion Laboratory, California Institute of Technology under a contract with NASA. This research made use of Astropy, a community-developed core Python package for Astronomy \citep{astropy:2013,astropy:2018,astropy:2022}.

%\begin{figure*}
%	\centering
%	\includegraphics[width=\textwidth]{fg7.png}
%	\caption{Panels (a) and (b) show the F200W - F356W versus F356W - F444W CCDs toward the SF1 and SF2 sub-regions are shown. The red arrow indicates the direction of interstellar extinction, with its length corresponding to \(A_{\rm V} = 20\) mag. The green and blue sources represent stars located inside and outside the IRDC regions, respectively, as represented by the green boxes in Figure~\ref{fg5}. Panels (c) and (d) show the histograms of the $A_{\rm V}$ distributions for stars located inside and outside the IRDCs toward SF1 and SF2, respectively, as shown in Figure~\ref{fg5}}
%	\label{fg7}
%\end{figure*}

%\begin{figure*}
%	\centering
%	\includegraphics[width=\textwidth]{fg8.pdf}
%	\caption{Panels (a) and (b) show the histogram distribution of $(A_{\rm V})$ toward SF1 and SF2, %respectively. Panels (c) and (d) show the histograms of the $A_{\rm V}$ distributions for stars located inside %and outside the IRDCs toward SF1 and SF2, respectively, as shown in Figure~\ref{fg5}.}
%	\label{fg8}
%\end{figure*}

%\begin{figure*}
%	\centering
%	\includegraphics[width=\textwidth]{fg9.png}
%	\caption{(a) \(A_{\rm V}\) map toward SF1 generated using the NN technique for sources with \(A_{\rm V} > 20\) mag. (b) \(A_{\rm V}\) map toward SF2 generated using the NN technique for sources with \(A_{\rm V} > 20\) mag. The star in each panel highlights the location of the massive protostar. The scale bar corresponds to 1 pc at a distance of 2.92 kpc. }
%	\label{fg8}
%\end{figure*}

\bibliographystyle{aasjournal}
\bibliography{reference}

@ARTICLE{johnstone03,
       author = {{Johnstone}, Doug and {Fiege}, Jason D. and {Redman}, R.~O. and {Feldman}, P.~A. and {Carey}, Sean J.},
        title = "{The G11.11-0.12 Infrared-dark Cloud: Anomalous Dust and a Nonmagnetic Isothermal Model}",
      journal = {\apjl},
         year = 2003,
        month = may,
       volume = {588},
       number = {1},
        pages = {L37-L40},
          doi = {10.1086/375524},
archivePrefix = {arXiv},
       eprint = {astro-ph/0303651},
 primaryClass = {astro-ph},
       adsurl = {https://ui.adsabs.harvard.edu/abs/2003ApJ...588L..37J}
}

@ARTICLE{henning10,
       author = {{Henning}, Th. and {Linz}, H. and {Krause}, O. and {Ragan}, S. and {Beuther}, H. and {Launhardt}, R. and {Nielbock}, M. and {Vasyunina}, T.},
        title = "{The seeds of star formation in the filamentary infrared-dark cloud G011.11-0.12}",
      journal = {\aap},
         year = 2010,
        month = jul,
       volume = {518},
          eid = {L95},
        pages = {L95},
          doi = {10.1051/0004-6361/201014635},
archivePrefix = {arXiv},
       eprint = {1005.1939},
 primaryClass = {astro-ph.GA},
       adsurl = {https://ui.adsabs.harvard.edu/abs/2010A&A...518L..95H}
}

@ARTICLE{gomez11,
       author = {{G{\'o}mez}, L. and {Wyrowski}, F. and {Pillai}, T. and {Leurini}, S. and {Menten}, K.~M.},
        title = "{High-angular resolution observations of methanol in the infrared dark cloud core G11.11-0.12P1}",
      journal = {\aap},
         year = 2011,
        month = may,
       volume = {529},
          eid = {A161},
        pages = {A161},
          doi = {10.1051/0004-6361/201016315},
archivePrefix = {arXiv},
       eprint = {1103.1320},
 primaryClass = {astro-ph.GA},
       adsurl = {https://ui.adsabs.harvard.edu/abs/2011A&A...529A.161G}
}

@ARTICLE{ragan15,
       author = {{Ragan}, Sarah E. and {Henning}, Thomas and {Beuther}, Henrik and {Linz}, Hendrik and {Zahorecz}, Sarolta},
        title = "{Fragmentation and kinematics of dense molecular cores in the filamentary infrared-dark cloud G011.11-0.12}",
      journal = {\aap},
         year = 2015,
        month = jan,
       volume = {573},
          eid = {A119},
        pages = {A119},
          doi = {10.1051/0004-6361/201424948},
archivePrefix = {arXiv},
       eprint = {1411.1911},
 primaryClass = {astro-ph.GA},
       adsurl = {https://ui.adsabs.harvard.edu/abs/2015A&A...573A.119R}
}

@ARTICLE{pillai15,
       author = {{Pillai}, T. and {Kauffmann}, J. and {Tan}, J.~C. and {Goldsmith}, P.~F. and {Carey}, S.~J. and {Menten}, K.~M.},
        title = "{Magnetic Fields in High-mass Infrared Dark Clouds}",
      journal = {\apj},
         year = 2015,
        month = jan,
       volume = {799},
       number = {1},
          eid = {74},
        pages = {74},
          doi = {10.1088/0004-637X/799/1/74},
archivePrefix = {arXiv},
       eprint = {1410.7390},
 primaryClass = {astro-ph.GA},
       adsurl = {https://ui.adsabs.harvard.edu/abs/2015ApJ...799...74P}
}

@ARTICLE{ngoc23,
       author = {{Bich Ngoc}, Nguyen and {Diep}, Pham Ngoc and {Hoang}, Thiem and {Tram}, Le Ngoc and {Chau Giang}, Nguyen and {Le}, Ngan and {Hoang}, Thuong Duc and {Phuong}, Nguyen Thi and {Nguyen}, Dieu D. and {Khang}, Nguyen Minh and {Truong Le}, Gia Bao},
        title = "{B-fields And dust in interstelLar fiLAments using Dust POLarization (BALLAD-POL): I. The massive filament G11.11-0.12 observed by SOFIA/HAWC+}",
      journal = {arXiv e-prints},
         year = 2023,
        month = feb,
          eid = {arXiv:2302.10543},
        pages = {arXiv:2302.10543},
archivePrefix = {arXiv},
       eprint = {2302.10543},
 primaryClass = {astro-ph.GA},
       adsurl = {https://ui.adsabs.harvard.edu/abs/2023arXiv230210543B}
}

@ARTICLE{Dolphin_2000,
       author = {{Dolphin}, Andrew E.},
        title = "{WFPC2 Stellar Photometry with HSTPHOT}",
      journal = {\pasp},
         year = 2000,
        month = oct,
       volume = {112},
       number = {776},
        pages = {1383-1396},
          doi = {10.1086/316630},
archivePrefix = {arXiv},
       eprint = {astro-ph/0006217},
 primaryClass = {astro-ph},
       adsurl = {https://ui.adsabs.harvard.edu/abs/2000PASP..112.1383D}
}

@ARTICLE{dewangan24x,
       author = {{Dewangan}, L.~K. and {Bhadari}, N.~K. and {Maity}, A.~K. and {Eswaraiah}, C. and {Sharma}, Saurabh and {Jadhav}, O.~R.},
        title = "{Galactic 'Snake' IRDC G11.11-0.12: a site of multiple hub-filament systems and colliding filamentary clouds}",
      journal = {\mnras},
         year = 2024,
        month = jan,
       volume = {527},
       number = {3},
        pages = {5895-5915},
          doi = {10.1093/mnras/stad3384},
archivePrefix = {arXiv},
       eprint = {2310.20404},
 primaryClass = {astro-ph.GA},
       adsurl = {https://ui.adsabs.harvard.edu/abs/2024MNRAS.527.5895D}
}

@software{Dolphin_2016,
       author = {{Dolphin}, Andrew},
        title = "{DOLPHOT: Stellar photometry}",
 howpublished = {Astrophysics Source Code Library, record ascl:1608.013},
         year = 2016,
        month = aug,
          eid = {ascl:1608.013},
archivePrefix = {ascl},
       eprint = {1608.013},
       adsurl = {https://ui.adsabs.harvard.edu/abs/2016ascl.soft08013D}
}

@ARTICLE{Weisz_2024,
       author = {{Weisz}, Daniel R. and {Dolphin}, Andrew E. and {Savino}, Alessandro and {McQuinn}, Kristen B.~W. and {Newman}, Max J.~B. and {Williams}, Benjamin F. and {Kallivayalil}, Nitya and {Anderson}, Jay and {Boyer}, Martha L. and {Correnti}, Matteo and {Geha}, Marla C. and {Sandstrom}, Karin M. and {Cole}, Andrew A. and {Warfield}, Jack T. and {Skillman}, Evan D. and {Cohen}, Roger E. and {Beaton}, Rachael and {Bressan}, Alessandro and {Bolatto}, Alberto and {Boylan-Kolchin}, Michael and {Brooks}, Alyson M. and {Bullock}, James S. and {Conroy}, Charlie and {Cooper}, Michael C. and {Dalcanton}, Julianne J. and {Dotter}, Aaron L. and {Fritz}, Tobias K. and {Garling}, Christopher T. and {Gennaro}, Mario and {Gilbert}, Karoline M. and {Girardi}, Leo and {Johnson}, Benjamin D. and {Johnson}, L. Clifton and {Kalirai}, Jason and {Kirby}, Evan N. and {Lang}, Dustin and {Marigo}, Paola and {Richstein}, Hannah and {Schlafly}, Edward F. and {Tollerud}, Erik J. and {Wetzel}, Andrew},
        title = "{The JWST Resolved Stellar Populations Early Release Science Program. V. DOLPHOT Stellar Photometry for NIRCam and NIRISS}",
      journal = {\apjs},
         year = 2024,
        month = apr,
       volume = {271},
       number = {2},
          eid = {47},
        pages = {47},
          doi = {10.3847/1538-4365/ad2600},
archivePrefix = {arXiv},
       eprint = {2402.03504},
 primaryClass = {astro-ph.GA},
       adsurl = {https://ui.adsabs.harvard.edu/abs/2024ApJS..271...47W}
}

@ARTICLE{Weisz_2023,
       author = {{Weisz}, Daniel R. and {McQuinn}, Kristen B.~W. and {Savino}, Alessandro and {Kallivayalil}, Nitya and {Anderson}, Jay and {Boyer}, Martha L. and {Correnti}, Matteo and {Geha}, Marla C. and {Dolphin}, Andrew E. and {Sandstrom}, Karin M. and {Cole}, Andrew A. and {Williams}, Benjamin F. and {Skillman}, Evan D. and {Cohen}, Roger E. and {Newman}, Max J.~B. and {Beaton}, Rachael and {Bressan}, Alessandro and {Bolatto}, Alberto and {Boylan-Kolchin}, Michael and {Brooks}, Alyson M. and {Bullock}, James S. and {Conroy}, Charlie and {Cooper}, M.~C. and {Dalcanton}, Julianne J. and {Dotter}, Aaron L. and {Fritz}, Tobias K. and {Garling}, Christopher T. and {Gennaro}, Mario and {Gilbert}, Karoline M. and {Girardi}, L{\'e}o and {Johnson}, Benjamin D. and {Johnson}, L. Clifton and {Kalirai}, Jason S. and {Kirby}, Evan N. and {Lang}, Dustin and {Marigo}, Paola and {Richstein}, Hannah and {Schlafly}, Edward F. and {Schmidt}, Judy and {Tollerud}, Erik J. and {Warfield}, Jack T. and {Wetzel}, Andrew},
        title = "{The JWST Resolved Stellar Populations Early Release Science Program. II. Survey Overview}",
      journal = {\apjs},
         year = 2023,
        month = sep,
       volume = {268},
       number = {1},
          eid = {15},
        pages = {15},
          doi = {10.3847/1538-4365/acdcfd},
archivePrefix = {arXiv},
       eprint = {2301.04659},
 primaryClass = {astro-ph.GA},
       adsurl = {https://ui.adsabs.harvard.edu/abs/2023ApJS..268...15W}
}

@ARTICLE{Warfield_2023,
       author = {{Warfield}, Jack T. and {Richstein}, Hannah and {Kallivayalil}, Nitya and {Cohen}, Roger E. and {Savino}, Alessandro and {Boyer}, Martha L. and {Garling}, Christopher T. and {Gennaro}, Mario and {McQuinn}, Kristen B.~W. and {Newman}, Max J.~B. and {Anderson}, Jay and {Cole}, Andrew A. and {Correnti}, Matteo and {Dolphin}, Andrew E. and {Geha}, Marla C. and {Sandstrom}, Karin M. and {Weisz}, Daniel R. and {Williams}, Benjamin F.},
        title = "{The JWST Resolved Stellar Populations Early Release Science Program. III. Photometric Star-Galaxy Separations for NIRCam}",
      journal = {Research Notes of the American Astronomical Society},
         year = 2023,
        month = feb,
       volume = {7},
       number = {2},
          eid = {23},
        pages = {23},
          doi = {10.3847/2515-5172/acbb72},
archivePrefix = {arXiv},
       eprint = {2301.07218},
 primaryClass = {astro-ph.IM},
       adsurl = {https://ui.adsabs.harvard.edu/abs/2023RNAAS...7...23W}
}

@ARTICLE{Indebetouw_2005,
       author = {{Indebetouw}, R. and {Mathis}, J.~S. and {Babler}, B.~L. and {Meade}, M.~R. and {Watson}, C. and {Whitney}, B.~A. and {Wolff}, M.~J. and {Wolfire}, M.~G. and {Cohen}, M. and {Bania}, T.~M. and {Benjamin}, R.~A. and {Clemens}, D.~P. and {Dickey}, J.~M. and {Jackson}, J.~M. and {Kobulnicky}, H.~A. and {Marston}, A.~P. and {Mercer}, E.~P. and {Stauffer}, J.~R. and {Stolovy}, S.~R. and {Churchwell}, E.},
        title = "{The Wavelength Dependence of Interstellar Extinction from 1.25 to 8.0 {\ensuremath{\mu}}m Using GLIMPSE Data}",
      journal = {\apj},
         year = 2005,
        month = feb,
       volume = {619},
       number = {2},
        pages = {931-938},
          doi = {10.1086/426679},
archivePrefix = {arXiv},
       eprint = {astro-ph/0406403},
 primaryClass = {astro-ph},
       adsurl = {https://ui.adsabs.harvard.edu/abs/2005ApJ...619..931I}
}

@ARTICLE{Gutermuth_2009,
       author = {{Gutermuth}, R.~A. and {Megeath}, S.~T. and {Myers}, P.~C. and {Allen}, L.~E. and {Pipher}, J.~L. and {Fazio}, G.~G.},
        title = "{A Spitzer Survey of Young Stellar Clusters Within One Kiloparsec of the Sun: Cluster Core Extraction and Basic Structural Analysis}",
      journal = {\apjs},
         year = 2009,
        month = sep,
       volume = {184},
       number = {1},
        pages = {18-83},
          doi = {10.1088/0067-0049/184/1/18},
archivePrefix = {arXiv},
       eprint = {0906.0201},
 primaryClass = {astro-ph.SR},
       adsurl = {https://ui.adsabs.harvard.edu/abs/2009ApJS..184...18G}
}

@ARTICLE{bhadari25,
       author = {{Bhadari}, N.~K. and {Dewangan}, L.~K. and {Jadhav}, O.~R. and {Hoque}, A. and {Pirogov}, L.~E. and {Goldsmith}, P.~F. and {Maity}, A.~K. and {Sharma}, S. and {Haj Ismail}, A. and {Baug}, T.},
        title = "{JWST-ALMA study of a hub-filament system in the nascent phase}",
      journal = {\aap},
         year = 2025,
        month = feb,
       volume = {694},
          eid = {L18},
        pages = {L18},
          doi = {10.1051/0004-6361/202452189},
archivePrefix = {arXiv},
       eprint = {2501.00506},
 primaryClass = {astro-ph.GA},
       adsurl = {https://ui.adsabs.harvard.edu/abs/2025A&A...694L..18B}
}

@INPROCEEDINGS{2005SPIE.5904....1R,
       author = {{Rieke}, Marcia J. and {Kelly}, Douglas and {Horner}, Scott},
        title = "{Overview of James Webb Space Telescope and NIRCam's Role}",
    booktitle = {Cryogenic Optical Systems and Instruments XI},
         year = 2005,
       editor = {{Heaney}, James B. and {Burriesci}, Lawrence G.},
       series = {Society of Photo-Optical Instrumentation Engineers (SPIE) Conference Series},
       volume = {5904},
        month = aug,
        pages = {1-8},
          doi = {10.1117/12.615554},
       adsurl = {https://ui.adsabs.harvard.edu/abs/2005SPIE.5904....1R}
}

@INPROCEEDINGS{2012SPIE.8442E..2NB,
       author = {{Beichman}, Charles A. and {Rieke}, Marcia and {Eisenstein}, Daniel and {Greene}, Thomas P. and {Krist}, John and {McCarthy}, Don and {Meyer}, Michael and {Stansberry}, John},
        title = "{Science opportunities with the near-IR camera (NIRCam) on the James Webb Space Telescope (JWST)}",
    booktitle = {Space Telescopes and Instrumentation 2012: Optical, Infrared, and Millimeter Wave},
         year = 2012,
       editor = {{Clampin}, Mark C. and {Fazio}, Giovanni G. and {MacEwen}, Howard A. and {Oschmann}, Jacobus M., Jr.},
       series = {Society of Photo-Optical Instrumentation Engineers (SPIE) Conference Series},
       volume = {8442},
        month = sep,
          eid = {84422N},
        pages = {84422N},
          doi = {10.1117/12.925447},
       adsurl = {https://ui.adsabs.harvard.edu/abs/2012SPIE.8442E..2NB}
}

@ARTICLE{rigby2023,
       author = {{Rigby}, Jane and {Perrin}, Marshall and {McElwain}, Michael and {Kimble}, Randy and {Friedman}, Scott and {Lallo}, Matt and {Doyon}, Ren{\'e} and {Feinberg}, Lee and {Ferruit}, Pierre and {Glasse}, Alistair and {Rieke}, Marcia and {Rieke}, George and {Wright}, Gillian and {Willott}, Chris and {Colon}, Knicole and {Milam}, Stefanie and {Neff}, Susan and {Stark}, Christopher and {Valenti}, Jeff and {Abell}, Jim and {Abney}, Faith and {Abul-Huda}, Yasin and {Scott Acton}, D. and {Adams}, Evan and {Adler}, David and {Aguilar}, Jonathan and {Ahmed}, Nasif and {Albert}, Lo{\"\i}c and {Alberts}, Stacey and {Aldridge}, David and {Allen}, Marsha and {Altenburg}, Martin and {{\'A}lvarez-M{\'a}rquez}, Javier and {Alves de Oliveira}, Catarina and {Andersen}, Greg and {Anderson}, Harry and {Anderson}, Sara and {Argyriou}, Ioannis and {Armstrong}, Amber and {Arribas}, Santiago and {Artigau}, Etienne and {Arvai}, Amanda and {Atkinson}, Charles and {Bacon}, Gregory and {Bair}, Thomas and {Banks}, Kimberly and {Barrientes}, Jaclyn and {Barringer}, Bruce and {Bartosik}, Peter and {Bast}, William and {Baudoz}, Pierre and {Beatty}, Thomas and {Bechtold}, Katie and {Beck}, Tracy and {Bergeron}, Eddie and {Bergkoetter}, Matthew and {Bhatawdekar}, Rachana and {Birkmann}, Stephan and {Blazek}, Ronald and {Blome}, Claire and {Boccaletti}, Anthony and {B{\"o}ker}, Torsten and {Boia}, John and {Bonaventura}, Nina and {Bond}, Nicholas and {Bosley}, Kari and {Boucarut}, Ray and {Bourque}, Matthew and {Bouwman}, Jeroen and {Bower}, Gary and {Bowers}, Charles and {Boyer}, Martha and {Bradley}, Larry and {Brady}, Greg and {Braun}, Hannah and {Breda}, David and {Bresnahan}, Pamela and {Bright}, Stacey and {Britt}, Christopher and {Bromenschenkel}, Asa and {Brooks}, Brian and {Brooks}, Keira and {Brown}, Bob and {Brown}, Matthew and {Brown}, Patricia and {Bunker}, Andy and {Burger}, Matthew and {Bushouse}, Howard and {Cale}, Steven and {Cameron}, Alex and {Cameron}, Peter and {Canipe}, Alicia and {Caplinger}, James and {Caputo}, Francis and {Cara}, Mihai and {Carey}, Larkin and {Carniani}, Stefano and {Carrasquilla}, Maria and {Carruthers}, Margaret and {Case}, Michael and {Catherine}, Riggs and {Chance}, Don and {Chapman}, George and {Charlot}, St{\'e}phane and {Charlow}, Brian and {Chayer}, Pierre and {Chen}, Bin and {Cherinka}, Brian and {Chichester}, Sarah and {Chilton}, Zack and {Chonis}, Taylor and {Clampin}, Mark and {Clark}, Charles and {Clark}, Kerry and {Coe}, Dan and {Coleman}, Benee and {Comber}, Brian and {Comeau}, Tom and {Connolly}, Dennis and {Cooper}, James and {Cooper}, Rachel and {Coppock}, Eric and {Correnti}, Matteo and {Cossou}, Christophe and {Coulais}, Alain and {Coyle}, Laura and {Cracraft}, Misty and {Curti}, Mirko and {Cuturic}, Steven and {Davis}, Katherine and {Davis}, Michael and {Dean}, Bruce and {DeLisa}, Amy and {deMeester}, Wim and {Dencheva}, Nadia and {Dencheva}, Nadezhda and {DePasquale}, Joseph and {Deschenes}, Jeremy and {Hunor Detre}, {\"O}rs and {Diaz}, Rosa and {Dicken}, Dan and {DiFelice}, Audrey and {Dillman}, Matthew and {Dixon}, William and {Doggett}, Jesse and {Donaldson}, Tom and {Douglas}, Rob and {DuPrie}, Kimberly and {Dupuis}, Jean and {Durning}, John and {Easmin}, Nilufar and {Eck}, Weston and {Edeani}, Chinwe and {Egami}, Eiichi and {Ehrenwinkler}, Ralf and {Eisenhamer}, Jonathan and {Eisenhower}, Michael and {Elie}, Michelle and {Elliott}, James and {Elliott}, Kyle and {Ellis}, Tracy and {Engesser}, Michael and {Espinoza}, Nestor and {Etienne}, Odessa and {Etxaluze}, Mireya and {Falini}, Patrick and {Feeney}, Matthew and {Ferry}, Malcolm and {Filippazzo}, Joseph and {Fincham}, Brian and {Fix}, Mees and {Flagey}, Nicolas and {Florian}, Michael and {Flynn}, Jim and {Fontanella}, Erin and {Ford}, Terrance and {Forshay}, Peter and {Fox}, Ori and {Franz}, David and {Fu}, Henry and {Fullerton}, Alexander and {Galkin}, Sergey and {Galyer}, Anthony and {Garc{\'\i}a Mar{\'\i}n}, Macarena and {Gardner}, Jonathan P. and {Gardner}, Lisa and {Garland}, Dennis and {Garrett}, Bruce and {Gasman}, Danny and {Gaspar}, Andras and {Gaudreau}, Daniel and {Gauthier}, Peter and {Geers}, Vincent and {Geithner}, Paul and {Gennaro}, Mario and {Giardino}, Giovanna and {Girard}, Julien and {Giuliano}, Mark and {Glassmire}, Kirk and {Glauser}, Adrian and {Glazer}, Stuart and {Godfrey}, John and {Golimowski}, David and {Gollnitz}, David and {Gong}, Fan and {Gonzaga}, Shireen and {Gordon}, Michael and {Gordon}, Karl and {Goudfrooij}, Paul and {Greene}, Thomas and {Greenhouse}, Matthew and {Grimaldi}, Stefano and {Groebner}, Andrew and {Grundy}, Timothy and {Guillard}, Pierre and {Gutman}, Irvin and {Ha}, Kong Q. and {Haderlein}, Peter and {Hagedorn}, Andria and {Hainline}, Kevin and {Haley}, Craig and {Hami}, Maryam and {Hamilton}, Forrest and {Hammel}, Heidi and {Hansen}, Carl and {Harkins}, Tom and {Harr}, Michael and {Hart}, Jessica and {Hart}, Quyen and {Hartig}, George and {Hashimoto}, Ryan and {Haskins}, Sujee and {Hathaway}, William and {Havey}, Keith and {Hayden}, Brian and {Hecht}, Karen and {Heller-Boyer}, Chris and {Henriques}, Caroline and {Henry}, Alaina and {Hermann}, Karl and {Hernandez}, Scarlin and {Hesman}, Brigette and {Hicks}, Brian and {Hilbert}, Bryan and {Hines}, Dean and {Hoffman}, Melissa and {Holfeltz}, Sherie and {Holler}, Bryan J. and {Hoppa}, Jennifer and {Hott}, Kyle and {Howard}, Joseph M. and {Howard}, Rick and {Hunter}, Alexander and {Hunter}, David and {Hurst}, Brendan and {Husemann}, Bernd and {Hustak}, Leah and {Ilinca Ignat}, Luminita and {Illingworth}, Garth and {Irish}, Sandra and {Jackson}, Wallace and {Jahromi}, Amir and {Jakobsen}, Peter and {James}, LeAndrea and {James}, Bryan and {Januszewski}, William and {Jenkins}, Ann and {Jirdeh}, Hussein and {Johnson}, Phillip and {Johnson}, Timothy and {Jones}, Vicki and {Jones}, Ron and {Jones}, Danny and {Jones}, Olivia and {Jordan}, Ian and {Jordan}, Margaret and {Jurczyk}, Sarah and {Jurling}, Alden and {Kaleida}, Catherine and {Kalmanson}, Phillip and {Kammerer}, Jens and {Kang}, Huijo and {Kao}, Shaw-Hong and {Karakla}, Diane and {Kavanagh}, Patrick and {Kelly}, Doug and {Kendrew}, Sarah and {Kennedy}, Herbert and {Kenny}, Deborah and {Keski-kuha}, Ritva and {Keyes}, Charles and {Kidwell}, Richard and {Kinzel}, Wayne and {Kirk}, Jeff and {Kirkpatrick}, Mark and {Kirshenblat}, Danielle and {Klaassen}, Pamela and {Knapp}, Bryan and {Scott Knight}, J. and {Knollenberg}, Perry and {Koehler}, Robert and {Koekemoer}, Anton and {Kovacs}, Aiden and {Kulp}, Trey and {Kumari}, Nimisha and {Kyprianou}, Mark and {La Massa}, Stephanie and {Labador}, Aurora and {Labiano}, Alvaro and {Lagage}, Pierre-Olivier and {Lajoie}, Charles-Philippe and {Lallo}, Matthew and {Lam}, May and {Lamb}, Tracy and {Lambros}, Scott and {Lampenfield}, Richard and {Langston}, James and {Larson}, Kirsten and {Law}, David and {Lawrence}, Jon and {Lee}, David and {Leisenring}, Jarron and {Lepo}, Kelly and {Leveille}, Michael and {Levenson}, Nancy and {Levine}, Marie and {Levy}, Zena and {Lewis}, Dan and {Lewis}, Hannah and {Libralato}, Mattia and {Lightsey}, Paul and {Link}, Miranda and {Liu}, Lily and {Lo}, Amy and {Lockwood}, Alexandra and {Logue}, Ryan and {Long}, Chris and {Long}, Douglas and {Loomis}, Charles and {Lopez-Caniego}, Marcos and {Lorenzo Alvarez}, Jose and {Love-Pruitt}, Jennifer and {Lucy}, Adrian and {Luetzgendorf}, Nora and {Maghami}, Peiman and {Maiolino}, Roberto and {Major}, Melissa and {Malla}, Sunita and {Malumuth}, Eliot and {Manjavacas}, Elena and {Mannfolk}, Crystal and {Marrione}, Amanda and {Marston}, Anthony and {Martel}, Andr{\'e} and {Maschmann}, Marc and {Masci}, Gregory and {Masciarelli}, Michaela and {Maszkiewicz}, Michael and {Mather}, John and {McKenzie}, Kenny and {McLean}, Brian and {McMaster}, Matthew and {Melbourne}, Katie and {Mel{\'e}ndez}, Marcio and {Menzel}, Michael and {Merz}, Kaiya and {Meyett}, Michele and {Meza}, Luis and {Miskey}, Cherie and {Misselt}, Karl and {Moller}, Christopher and {Morrison}, Jane and {Morse}, Ernie and {Moseley}, Harvey and {Mosier}, Gary and {Mountain}, Matt and {Mueckay}, Julio and {Mueller}, Michael and {Mullally}, Susan and {Murphy}, Jess and {Murray}, Katherine and {Murray}, Claire and {Mustelier}, David and {Muzerolle}, James and {Mycroft}, Matthew and {Myers}, Richard and {Myrick}, Kaila and {Nanavati}, Shashvat and {Nance}, Elizabeth and {Nayak}, Omnarayani and {Naylor}, Bret and {Nelan}, Edmund and {Nickson}, Bryony and {Nielson}, Alethea and {Nieto-Santisteban}, Maria and {Nikolov}, Nikolay and {Noriega-Crespo}, Alberto and {O'Shaughnessy}, Brian and {O'Sullivan}, Brian and {Ochs}, William and {Ogle}, Patrick and {Oleszczuk}, Brenda and {Olmsted}, Joseph and {Osborne}, Shannon and {Ottens}, Richard and {Owens}, Beverly and {Pacifici}, Camilla and {Pagan}, Alyssa and {Page}, James and {Park}, Sang and {Parrish}, Keith and {Patapis}, Polychronis and {Paul}, Lee and {Pauly}, Tyler and {Pavlovsky}, Cheryl and {Pedder}, Andrew and {Peek}, Matthew and {Pena-Guerrero}, Maria and {Penanen}, Konstantin and {Perez}, Yesenia and {Perna}, Michele and {Perriello}, Beth and {Phillips}, Kevin and {Pietraszkiewicz}, Martin and {Pinaud}, Jean-Paul and {Pirzkal}, Norbert and {Pitman}, Joseph and {Piwowar}, Aidan and {Platais}, Vera and {Player}, Danielle and {Plesha}, Rachel and {Pollizi}, Joe and {Polster}, Ethan and {Pontoppidan}, Klaus and {Porterfield}, Blair and {Proffitt}, Charles and {Pueyo}, Laurent and {Pulliam}, Christine and {Quirt}, Brian and {Quispe Neira}, Irma and {Ramos Alarcon}, Rafael and {Ramsay}, Leah and {Rapp}, Greg and {Rapp}, Robert and {Rauscher}, Bernard and {Ravindranath}, Swara and {Rawle}, Timothy and {Regan}, Michael and {Reichard}, Timothy A. and {Reis}, Carl and {Ressler}, Michael E. and {Rest}, Armin and {Reynolds}, Paul and {Rhue}, Timothy and {Richon}, Karen and {Rickman}, Emily and {Ridgaway}, Michael and {Ritchie}, Christine and {Rix}, Hans-Walter and {Robberto}, Massimo and {Robinson}, Gregory and {Robinson}, Michael and {Robinson}, Orion and {Rock}, Frank and {Rodriguez}, David and {Rodriguez Del Pino}, Bruno and {Roellig}, Thomas and {Rohrbach}, Scott and {Roman}, Anthony and {Romelfanger}, Fred and {Rose}, Perry and {Roteliuk}, Anthony and {Roth}, Marc and {Rothwell}, Braden and {Rowlands}, Neil and {Roy}, Arpita and {Royer}, Pierre and {Royle}, Patricia and {Rui}, Chunlei and {Rumler}, Peter and {Runnels}, Joel and {Russ}, Melissa and {Rustamkulov}, Zafar and {Ryden}, Grant and {Ryer}, Holly and {Sabata}, Modhumita and {Sabatke}, Derek and {Sabbi}, Elena and {Samuelson}, Bridget and {Sapp}, Benjamin and {Sappington}, Bradley and {Sargent}, B. and {Sauer}, Arne and {Scheithauer}, Silvia and {Schlawin}, Everett and {Schlitz}, Joseph and {Schmitz}, Tyler and {Schneider}, Analyn and {Schreiber}, J{\"u}rgen and {Schulze}, Vonessa and {Schwab}, Ryan and {Scott}, John and {Sembach}, Kenneth and {Shanahan}, Clare and {Shaughnessy}, Bryan and {Shaw}, Richard and {Shawger}, Nanci and {Shay}, Christopher and {Sheehan}, Evan and {Shen}, Sharon and {Sherman}, Allan and {Shiao}, Bernard and {Shih}, Hsin-Yi and {Shivaei}, Irene and {Sienkiewicz}, Matthew and {Sing}, David and {Sirianni}, Marco and {Sivaramakrishnan}, Anand and {Skipper}, Joy and {Sloan}, G.~C. and {Slocum}, Christine and {Slowinski}, Steven and {Smith}, Erin and {Smith}, Eric and {Smith}, Denise and {Smith}, Corbett and {Snyder}, Gregory and {Soh}, Warren and {Tony Sohn}, Sangmo and {Soto}, Christian and {Spencer}, Richard and {Stallcup}, Scott and {Stansberry}, John and {Starr}, Carl and {Starr}, Elysia and {Stewart}, Alphonso and {Stiavelli}, Massimo and {Straughn}, Amber and {Strickland}, David and {Stys}, Jeff and {Summers}, Francis and {Sun}, Fengwu and {Sunnquist}, Ben and {Swade}, Daryl and {Swam}, Michael and {Swaters}, Robert and {Swoish}, Robby and {Taylor}, Joanna M. and {Taylor}, Rolanda and {Te Plate}, Maurice and {Tea}, Mason and {Teague}, Kelly and {Telfer}, Randal and {Temim}, Tea and {Thatte}, Deepashri and {Thompson}, Christopher and {Thompson}, Linda and {Thomson}, Shaun and {Tikkanen}, Tuomo and {Tippet}, William and {Todd}, Connor and {Toolan}, Sharon and {Tran}, Hien and {Trejo}, Edwin and {Truong}, Justin and {Tsukamoto}, Chris and {Tustain}, Samuel and {Tyra}, Harrison and {Ubeda}, Leonardo and {Underwood}, Kelli and {Uzzo}, Michael and {Van Campen}, Julie and {Vandal}, Thomas and {Vandenbussche}, Bart and {Vila}, Bego{\~n}a and {Volk}, Kevin and {Wahlgren}, Glenn and {Waldman}, Mark and {Walker}, Chanda and {Wander}, Michel and {Warfield}, Christine and {Warner}, Gerald and {Wasiak}, Matthew and {Watkins}, Mitchell and {Weaver}, Andrew and {Weilert}, Mark and {Weiser}, Nick and {Weiss}, Ben and {Weissman}, Sarah and {Welty}, Alan and {West}, Garrett and {Wheate}, Lauren and {Wheatley}, Elizabeth and {Wheeler}, Thomas and {White}, Rick and {Whiteaker}, Kevin and {Whitehouse}, Paul and {Whiteleather}, Jennifer and {Whitman}, William and {Williams}, Christina and {Willmer}, Christopher and {Willoughby}, Scott and {Wilson}, Andrew and {Wirth}, Gregory and {Wislowski}, Emily and {Wolf}, Erin and {Wolfe}, David and {Wolff}, Schuyler and {Workman}, Bill and {Wright}, Ray and {Wu}, Carl and {Wu}, Rai and {Wymer}, Kristen and {Yates}, Kayla and {Yeager}, Christopher and {Yeates}, Jared and {Yerger}, Ethan and {Yoon}, Jinmi and {Young}, Alice and {Yu}, Susan and {Zak}, Dean and {Zeidler}, Peter and {Zhou}, Julia and {Zielinski}, Thomas and {Zincke}, Cristian and {Zonak}, Stephanie},
        title = "{The Science Performance of JWST as Characterized in Commissioning}",
      journal = {\pasp},
         year = 2023,
        month = apr,
       volume = {135},
       number = {1046},
          eid = {048001},
        pages = {048001},
          doi = {10.1088/1538-3873/acb293},
archivePrefix = {arXiv},
       eprint = {2207.05632},
 primaryClass = {astro-ph.IM},
       adsurl = {https://ui.adsabs.harvard.edu/abs/2023PASP..135d8001R}
}

@ARTICLE{bhavya13,
       author = {{Bhavya}, B. and {Subramaniam}, Annapurni and {Kuriakose}, V.~C.},
        title = "{Study of young stellar objects and associated filamentary structures in the inner Galaxy}",
      journal = {\mnras},
         year = 2013,
        month = oct,
       volume = {435},
       number = {1},
        pages = {663-678},
          doi = {10.1093/mnras/stt1324},
archivePrefix = {arXiv},
       eprint = {1307.5225},
 primaryClass = {astro-ph.SR},
       adsurl = {https://ui.adsabs.harvard.edu/abs/2013MNRAS.435..663B}
}

@ARTICLE{carey98,
       author = {{Carey}, Sean J. and {Clark}, F.~O. and {Egan}, M.~P. and {Price}, S.~D. and {Shipman}, R.~F. and {Kuchar}, T.~A.},
        title = "{The Physical Properties of the Midcourse Space Experiment Galactic Infrared-dark Clouds}",
      journal = {\apj},
         year = 1998,
        month = dec,
       volume = {508},
       number = {2},
        pages = {721-728},
          doi = {10.1086/306438},
       adsurl = {https://ui.adsabs.harvard.edu/abs/1998ApJ...508..721C}
}

@ARTICLE{carey00,
       author = {{Carey}, Sean J. and {Feldman}, P.~A. and {Redman}, R.~O. and {Egan}, M.~P. and {MacLeod}, J.~M. and {Price}, S.~D.},
        title = "{Submillimeter Observations of Midcourse Space Experiment Galactic Infrared-Dark Clouds}",
      journal = {\apjl},
         year = 2000,
        month = nov,
       volume = {543},
       number = {2},
        pages = {L157-L161},
          doi = {10.1086/317270},
       adsurl = {https://ui.adsabs.harvard.edu/abs/2000ApJ...543L.157C}
}

@ARTICLE{pillai06,
       author = {{Pillai}, T. and {Wyrowski}, F. and {Menten}, K.~M. and {Kr{\"u}gel}, E.},
        title = "{High mass star formation in the infrared dark cloud G11.11-0.12}",
      journal = {\aap},
         year = 2006,
        month = mar,
       volume = {447},
       number = {3},
        pages = {929-936},
          doi = {10.1051/0004-6361:20042145},
archivePrefix = {arXiv},
       eprint = {astro-ph/0510622},
 primaryClass = {astro-ph},
       adsurl = {https://ui.adsabs.harvard.edu/abs/2006A&A...447..929P}
}

@ARTICLE{chen10,
       author = {{Chen}, Xi and {Shen}, Zhi-Qiang and {Li}, Jing-Jing and {Xu}, Ye and {He}, Jin-Hua},
        title = "{A Search for Infall Evidence in EGOs. I. The Northern Sample}",
      journal = {\apj},
         year = 2010,
        month = feb,
       volume = {710},
       number = {1},
        pages = {150-169},
          doi = {10.1088/0004-637X/710/1/150},
archivePrefix = {arXiv},
       eprint = {0912.3631},
 primaryClass = {astro-ph.SR},
       adsurl = {https://ui.adsabs.harvard.edu/abs/2010ApJ...710..150C}
}

@ARTICLE{chen22,
       author = {{Chen}, Zhiwei and {Sefako}, Ramotholo and {Yang}, Yang and {Jiang}, Zhibo and {Su}, Yang and {Zhang}, Shaobo and {Zhou}, Xin},
        title = "{The role of magnetic fields in the formation of the filamentary infrared dark cloud G11.11-0.12}",
      journal = {\mnras},
         year = 2023,
        month = oct,
       volume = {525},
       number = {1},
        pages = {107-122},
          doi = {10.1093/mnras/stad2259},
archivePrefix = {arXiv},
       eprint = {2207.03695},
 primaryClass = {astro-ph.GA},
       adsurl = {https://ui.adsabs.harvard.edu/abs/2023MNRAS.525..107C}
}

@ARTICLE{shipman14,
       author = {{Shipman}, R.~F. and {van der Tak}, F.~F.~S. and {Wyrowski}, F. and {Herpin}, F. and {Frieswijk}, W.},
        title = "{The physical conditions in IRDC clumps from Herschel/HIFI observations of H$_{2}$O}",
      journal = {\aap},
         year = 2014,
        month = oct,
       volume = {570},
          eid = {A51},
        pages = {A51},
          doi = {10.1051/0004-6361/201423912},
archivePrefix = {arXiv},
       eprint = {1408.1515},
 primaryClass = {astro-ph.SR},
       adsurl = {https://ui.adsabs.harvard.edu/abs/2014A&A...570A..51S}
}

@ARTICLE{rosero14,
       author = {{Rosero}, V. and {Hofner}, P. and {McCoy}, M. and {Kurtz}, S. and {Menten}, K.~M. and {Wyrowski}, F. and {Araya}, E.~D. and {Loinard}, L. and {Carrasco-Gonz{\'a}lez}, C. and {Rodr{\'\i}guez}, L.~F. and {Cesaroni}, R. and {Ellingsen}, S.~P.},
        title = "{Weak and Compact Radio Emission in Early Massive Star Formation Regions: An Ionized Jet toward G11.11-0.12P1}",
      journal = {\apj},
         year = 2014,
        month = dec,
       volume = {796},
       number = {2},
          eid = {130},
        pages = {130},
          doi = {10.1088/0004-637X/796/2/130},
archivePrefix = {arXiv},
       eprint = {1410.2558},
 primaryClass = {astro-ph.SR},
       adsurl = {https://ui.adsabs.harvard.edu/abs/2014ApJ...796..130R}
}

@ARTICLE{wang14,
       author = {{Wang}, Ke and {Zhang}, Qizhou and {Testi}, Leonardo and {van der Tak}, Floris and {Wu}, Yuefang and {Zhang}, Huawei and {Pillai}, Thushara and {Wyrowski}, Friedrich and {Carey}, Sean and {Ragan}, Sarah E. and {Henning}, Thomas},
        title = "{Hierarchical fragmentation and differential star formation in the Galactic `Snake': infrared dark cloud G11.11-0.12}",
      journal = {\mnras},
         year = 2014,
        month = apr,
       volume = {439},
       number = {4},
        pages = {3275-3293},
          doi = {10.1093/mnras/stu127},
archivePrefix = {arXiv},
       eprint = {1401.4157},
 primaryClass = {astro-ph.GA},
       adsurl = {https://ui.adsabs.harvard.edu/abs/2014MNRAS.439.3275W}
}

@ARTICLE{pillai19,
       author = {{Pillai}, Thushara and {Kauffmann}, Jens and {Zhang}, Qizhou and {Sanhueza}, Patricio and {Leurini}, Silvia and {Wang}, Ke and {Sridharan}, T.~K. and {K{\"o}nig}, Carsten},
        title = "{Massive and low-mass protostars in massive ``starless'' cores}",
      journal = {\aap},
         year = 2019,
        month = feb,
       volume = {622},
          eid = {A54},
        pages = {A54},
          doi = {10.1051/0004-6361/201732570},
archivePrefix = {arXiv},
       eprint = {1901.07582},
 primaryClass = {astro-ph.GA},
       adsurl = {https://ui.adsabs.harvard.edu/abs/2019A&A...622A..54P}
}

@ARTICLE{tafoya21,
       author = {{Tafoya}, Daniel and {Sanhueza}, Patricio and {Zhang}, Qizhou and {Li}, Shanghuo and {Guzm{\'a}n}, Andr{\'e}s E. and {Silva}, Andrea and {de la Fuente}, Eduardo and {Lu}, Xing and {Morii}, Kaho and {Tatematsu}, Ken'ichi and {Contreras}, Yanett and {Izumi}, Natsuko and {Jackson}, James M. and {Nakamura}, Fumitaka and {Sakai}, Takeshi},
        title = "{The ALMA Survey of 70 {\ensuremath{\mu}}m Dark High-mass Clumps in Early Stages (ASHES). III. A Young Molecular Outflow Driven by a Decelerating Jet}",
      journal = {\apj},
         year = 2021,
        month = jun,
       volume = {913},
       number = {2},
          eid = {131},
        pages = {131},
          doi = {10.3847/1538-4357/abf5da},
archivePrefix = {arXiv},
       eprint = {2104.02625},
 primaryClass = {astro-ph.GA},
       adsurl = {https://ui.adsabs.harvard.edu/abs/2021ApJ...913..131T}
}

@ARTICLE{kainulainen13,
       author = {{Kainulainen}, J. and {Ragan}, S.~E. and {Henning}, T. and {Stutz}, A.},
        title = "{High-fidelity view of the structure and fragmentation of the high-mass, filamentary IRDC G11.11-0.12}",
      journal = {\aap},
         year = 2013,
        month = sep,
       volume = {557},
          eid = {A120},
        pages = {A120},
          doi = {10.1051/0004-6361/201321760},
archivePrefix = {arXiv},
       eprint = {1305.6383},
 primaryClass = {astro-ph.GA},
       adsurl = {https://ui.adsabs.harvard.edu/abs/2013A&A...557A.120K}
}

@ARTICLE{schneider15,
       author = {{Schneider}, N. and {Csengeri}, T. and {Klessen}, R.~S. and {Tremblin}, P. and {Ossenkopf}, V. and {Peretto}, N. and {Simon}, R. and {Bontemps}, S. and {Federrath}, C.},
        title = "{Understanding star formation in molecular clouds. II. Signatures of gravitational collapse of IRDCs}",
      journal = {\aap},
         year = 2015,
        month = jun,
       volume = {578},
          eid = {A29},
        pages = {A29},
          doi = {10.1051/0004-6361/201424375},
archivePrefix = {arXiv},
       eprint = {1406.3134},
 primaryClass = {astro-ph.GA},
       adsurl = {https://ui.adsabs.harvard.edu/abs/2015A&A...578A..29S}
}

@ARTICLE{lin17,
       author = {{Lin}, Yuxin and {Liu}, Hauyu Baobab and {Dale}, James E. and {Li}, Di and {Busquet}, Gemma and {Zhang}, Zhi-Yu and {Ginsburg}, Adam and {Galv{\'a}n-Madrid}, Roberto and {Kov{\'a}cs}, Attila and {Koch}, Eric and {Qian}, Lei and {Wang}, Ke and {Longmore}, Steve and {Chen}, Huei-Ru and {Walker}, Daniel},
        title = "{Cloud Structure of Three Galactic Infrared Dark Star-forming Regions from Combining Ground- and Space-based Bolometric Observations}",
      journal = {\apj},
         year = 2017,
        month = may,
       volume = {840},
       number = {1},
          eid = {22},
        pages = {22},
          doi = {10.3847/1538-4357/aa6c67},
archivePrefix = {arXiv},
       eprint = {1704.06448},
 primaryClass = {astro-ph.GA},
       adsurl = {https://ui.adsabs.harvard.edu/abs/2017ApJ...840...22L}
}

@ARTICLE{urquhart18,
       author = {{Urquhart}, J.~S. and {K{\"o}nig}, C. and {Giannetti}, A. and {Leurini}, S. and {Moore}, T.~J.~T. and {Eden}, D.~J. and {Pillai}, T. and {Thompson}, M.~A. and {Braiding}, C. and {Burton}, M.~G. and {Csengeri}, T. and {Dempsey}, J.~T. and {Figura}, C. and {Froebrich}, D. and {Menten}, K.~M. and {Schuller}, F. and {Smith}, M.~D. and {Wyrowski}, F.},
        title = "{ATLASGAL - properties of a complete sample of Galactic clumps}",
      journal = {\mnras},
         year = 2018,
        month = jan,
       volume = {473},
       number = {1},
        pages = {1059-1102},
          doi = {10.1093/mnras/stx2258},
archivePrefix = {arXiv},
       eprint = {1709.00392},
 primaryClass = {astro-ph.GA},
       adsurl = {https://ui.adsabs.harvard.edu/abs/2018MNRAS.473.1059U}
}

@ARTICLE{rathborne06,
       author = {{Rathborne}, J.~M. and {Jackson}, J.~M. and {Simon}, R.},
        title = "{Infrared Dark Clouds: Precursors to Star Clusters}",
      journal = {\apj},
         year = 2006,
        month = apr,
       volume = {641},
       number = {1},
        pages = {389-405},
          doi = {10.1086/500423},
archivePrefix = {arXiv},
       eprint = {astro-ph/0602246},
 primaryClass = {astro-ph},
       adsurl = {https://ui.adsabs.harvard.edu/abs/2006ApJ...641..389R}
}

@ARTICLE{Benjamin_2003,
       author = {{Benjamin}, Robert A. and {Churchwell}, E. and {Babler}, Brian L. and {Bania}, T.~M. and {Clemens}, Dan P. and {Cohen}, Martin and {Dickey}, John M. and {Indebetouw}, R{\'e}my and {Jackson}, James M. and {Kobulnicky}, Henry A. and {Lazarian}, Alex and {Marston}, A.~P. and {Mathis}, John S. and {Meade}, Marilyn R. and {Seager}, Sara and {Stolovy}, S.~R. and {Watson}, C. and {Whitney}, Barbara A. and {Wolff}, Michael J. and {Wolfire}, Mark G.},
        title = "{GLIMPSE. I. An SIRTF Legacy Project to Map the Inner Galaxy}",
      journal = {\pasp},
         year = 2003,
        month = aug,
       volume = {115},
       number = {810},
        pages = {953-964},
          doi = {10.1086/376696},
archivePrefix = {arXiv},
       eprint = {astro-ph/0306274},
 primaryClass = {astro-ph},
       adsurl = {https://ui.adsabs.harvard.edu/abs/2003PASP..115..953B}
}

@ARTICLE{Lucas_2008,
       author = {{Lucas}, P.~W. and {Hoare}, M.~G. and {Longmore}, A. and {Schr{\"o}der}, A.~C. and {Davis}, C.~J. and {Adamson}, A. and {Bandyopadhyay}, R.~M. and {de Grijs}, R. and {Smith}, M. and {Gosling}, A. and {Mitchison}, S. and {G{\'a}sp{\'a}r}, A. and {Coe}, M. and {Tamura}, M. and {Parker}, Q. and {Irwin}, M. and {Hambly}, N. and {Bryant}, J. and {Collins}, R.~S. and {Cross}, N. and {Evans}, D.~W. and {Gonzalez-Solares}, E. and {Hodgkin}, S. and {Lewis}, J. and {Read}, M. and {Riello}, M. and {Sutorius}, E.~T.~W. and {Lawrence}, A. and {Drew}, J.~E. and {Dye}, S. and {Thompson}, M.~A.},
        title = "{The UKIDSS Galactic Plane Survey}",
      journal = {\mnras},
         year = 2008,
        month = nov,
       volume = {391},
       number = {1},
        pages = {136-163},
          doi = {10.1111/j.1365-2966.2008.13924.x},
archivePrefix = {arXiv},
       eprint = {0712.0100},
 primaryClass = {astro-ph},
       adsurl = {https://ui.adsabs.harvard.edu/abs/2008MNRAS.391..136L}
}

@ARTICLE{Lawrence_2007,
       author = {{Lawrence}, A. and {Warren}, S.~J. and {Almaini}, O. and {Edge}, A.~C. and {Hambly}, N.~C. and {Jameson}, R.~F. and {Lucas}, P. and {Casali}, M. and {Adamson}, A. and {Dye}, S. and {Emerson}, J.~P. and {Foucaud}, S. and {Hewett}, P. and {Hirst}, P. and {Hodgkin}, S.~T. and {Irwin}, M.~J. and {Lodieu}, N. and {McMahon}, R.~G. and {Simpson}, C. and {Smail}, I. and {Mortlock}, D. and {Folger}, M.},
        title = "{The UKIRT Infrared Deep Sky Survey (UKIDSS)}",
      journal = {\mnras},
         year = 2007,
        month = aug,
       volume = {379},
       number = {4},
        pages = {1599-1617},
          doi = {10.1111/j.1365-2966.2007.12040.x},
archivePrefix = {arXiv},
       eprint = {astro-ph/0604426},
 primaryClass = {astro-ph},
       adsurl = {https://ui.adsabs.harvard.edu/abs/2007MNRAS.379.1599L}
}

@ARTICLE{Hodgkin_2009,
       author = {{Hodgkin}, S.~T. and {Irwin}, M.~J. and {Hewett}, P.~C. and {Warren}, S.~J.},
        title = "{The UKIRT wide field camera ZYJHK photometric system: calibration from 2MASS}",
      journal = {\mnras},
         year = 2009,
        month = apr,
       volume = {394},
       number = {2},
        pages = {675-692},
          doi = {10.1111/j.1365-2966.2008.14387.x},
archivePrefix = {arXiv},
       eprint = {0812.3081},
 primaryClass = {astro-ph},
       adsurl = {https://ui.adsabs.harvard.edu/abs/2009MNRAS.394..675H}
}

@ARTICLE{Dewangan_2023,
       author = {{Dewangan}, L.~K. and {Bhadari}, N.~K. and {Men'shchikov}, A. and {Chung}, E.~J. and {Devaraj}, R. and {Lee}, C.~W. and {Maity}, A.~K. and {Baug}, T.},
        title = "{IC 5146 Dark Streamer: The First Reliable Candidate of Edge Collapse, Hub-filament Systems, and Intertwined Sub-filaments}",
      journal = {\apj},
         year = 2023,
        month = mar,
       volume = {946},
       number = {1},
          eid = {22},
        pages = {22},
          doi = {10.3847/1538-4357/acbccc},
archivePrefix = {arXiv},
       eprint = {2302.07502},
 primaryClass = {astro-ph.GA},
       adsurl = {https://ui.adsabs.harvard.edu/abs/2023ApJ...946...22D}
}

@article{astropy:2013,
Adsurl = {http://adsabs.harvard.edu/abs/2013A%26A...558A..33A},
Archiveprefix = {arXiv},
Author = {{Astropy Collaboration} and {Robitaille}, T.~P. and {Tollerud}, E.~J. and {Greenfield}, P. and {Droettboom}, M. and {Bray}, E. and {Aldcroft}, T. and {Davis}, M. and {Ginsburg}, A. and {Price-Whelan}, A.~M. and {Kerzendorf}, W.~E. and {Conley}, A. and {Crighton}, N. and {Barbary}, K. and {Muna}, D. and {Ferguson}, H. and {Grollier}, F. and {Parikh}, M.~M. and {Nair}, P.~H. and {Unther}, H.~M. and {Deil}, C. and {Woillez}, J. and {Conseil}, S. and {Kramer}, R. and {Turner}, J.~E.~H. and {Singer}, L. and {Fox}, R. and {Weaver}, B.~A. and {Zabalza}, V. and {Edwards}, Z.~I. and {Azalee Bostroem}, K. and {Burke}, D.~J. and {Casey}, A.~R. and {Crawford}, S.~M. and {Dencheva}, N. and {Ely}, J. and {Jenness}, T. and {Labrie}, K. and {Lim}, P.~L. and {Pierfederici}, F. and {Pontzen}, A. and {Ptak}, A. and {Refsdal}, B. and {Servillat}, M. and {Streicher}, O.},
Doi = {10.1051/0004-6361/201322068},
Eid = {A33},
Eprint = {1307.6212},
Journal = {\aap},
Month = oct,
Pages = {A33},
Primaryclass = {astro-ph.IM},
Title = {{Astropy: A community Python package for astronomy}},
Volume = 558,
Year = 2013}

@ARTICLE{astropy:2018,
       author = {{Astropy Collaboration} and {Price-Whelan}, A.~M. and
         {Sip{\H{o}}cz}, B.~M. and {G{\"u}nther}, H.~M. and {Lim}, P.~L. and
         {Crawford}, S.~M. and {Conseil}, S. and {Shupe}, D.~L. and
         {Craig}, M.~W. and {Dencheva}, N. and {Ginsburg}, A. and {Vand
        erPlas}, J.~T. and {Bradley}, L.~D. and {P{\'e}rez-Su{\'a}rez}, D. and
         {de Val-Borro}, M. and {Aldcroft}, T.~L. and {Cruz}, K.~L. and
         {Robitaille}, T.~P. and {Tollerud}, E.~J. and {Ardelean}, C. and
         {Babej}, T. and {Bach}, Y.~P. and {Bachetti}, M. and {Bakanov}, A.~V. and
         {Bamford}, S.~P. and {Barentsen}, G. and {Barmby}, P. and
         {Baumbach}, A. and {Berry}, K.~L. and {Biscani}, F. and {Boquien}, M. and
         {Bostroem}, K.~A. and {Bouma}, L.~G. and {Brammer}, G.~B. and
         {Bray}, E.~M. and {Breytenbach}, H. and {Buddelmeijer}, H. and
         {Burke}, D.~J. and {Calderone}, G. and {Cano Rodr{\'\i}guez}, J.~L. and
         {Cara}, M. and {Cardoso}, J.~V.~M. and {Cheedella}, S. and {Copin}, Y. and
         {Corrales}, L. and {Crichton}, D. and {D'Avella}, D. and {Deil}, C. and
         {Depagne}, {\'E}. and {Dietrich}, J.~P. and {Donath}, A. and
         {Droettboom}, M. and {Earl}, N. and {Erben}, T. and {Fabbro}, S. and
         {Ferreira}, L.~A. and {Finethy}, T. and {Fox}, R.~T. and
         {Garrison}, L.~H. and {Gibbons}, S.~L.~J. and {Goldstein}, D.~A. and
         {Gommers}, R. and {Greco}, J.~P. and {Greenfield}, P. and
         {Groener}, A.~M. and {Grollier}, F. and {Hagen}, A. and {Hirst}, P. and
         {Homeier}, D. and {Horton}, A.~J. and {Hosseinzadeh}, G. and {Hu}, L. and
         {Hunkeler}, J.~S. and {Ivezi{\'c}}, {\v{Z}}. and {Jain}, A. and
         {Jenness}, T. and {Kanarek}, G. and {Kendrew}, S. and {Kern}, N.~S. and
         {Kerzendorf}, W.~E. and {Khvalko}, A. and {King}, J. and {Kirkby}, D. and
         {Kulkarni}, A.~M. and {Kumar}, A. and {Lee}, A. and {Lenz}, D. and
         {Littlefair}, S.~P. and {Ma}, Z. and {Macleod}, D.~M. and
         {Mastropietro}, M. and {McCully}, C. and {Montagnac}, S. and
         {Morris}, B.~M. and {Mueller}, M. and {Mumford}, S.~J. and {Muna}, D. and
         {Murphy}, N.~A. and {Nelson}, S. and {Nguyen}, G.~H. and
         {Ninan}, J.~P. and {N{\"o}the}, M. and {Ogaz}, S. and {Oh}, S. and
         {Parejko}, J.~K. and {Parley}, N. and {Pascual}, S. and {Patil}, R. and
         {Patil}, A.~A. and {Plunkett}, A.~L. and {Prochaska}, J.~X. and
         {Rastogi}, T. and {Reddy Janga}, V. and {Sabater}, J. and
         {Sakurikar}, P. and {Seifert}, M. and {Sherbert}, L.~E. and
         {Sherwood-Taylor}, H. and {Shih}, A.~Y. and {Sick}, J. and
         {Silbiger}, M.~T. and {Singanamalla}, S. and {Singer}, L.~P. and
         {Sladen}, P.~H. and {Sooley}, K.~A. and {Sornarajah}, S. and
         {Streicher}, O. and {Teuben}, P. and {Thomas}, S.~W. and
         {Tremblay}, G.~R. and {Turner}, J.~E.~H. and {Terr{\'o}n}, V. and
         {van Kerkwijk}, M.~H. and {de la Vega}, A. and {Watkins}, L.~L. and
         {Weaver}, B.~A. and {Whitmore}, J.~B. and {Woillez}, J. and
         {Zabalza}, V. and {Astropy Contributors}},
        title = "{The Astropy Project: Building an Open-science Project and Status of the v2.0 Core Package}",
      journal = {\aj},
         year = 2018,
        month = sep,
       volume = {156},
       number = {3},
          eid = {123},
        pages = {123},
          doi = {10.3847/1538-3881/aabc4f},
archivePrefix = {arXiv},
       eprint = {1801.02634},
 primaryClass = {astro-ph.IM},
       adsurl = {https://ui.adsabs.harvard.edu/abs/2018AJ....156..123A}
}

@ARTICLE{astropy:2022,
       author = {{Astropy Collaboration} and {Price-Whelan}, Adrian M. and {Lim}, Pey Lian and {Earl}, Nicholas and {Starkman}, Nathaniel and {Bradley}, Larry and {Shupe}, David L. and {Patil}, Aarya A. and {Corrales}, Lia and {Brasseur}, C.~E. and {N{"o}the}, Maximilian and {Donath}, Axel and {Tollerud}, Erik and {Morris}, Brett M. and {Ginsburg}, Adam and {Vaher}, Eero and {Weaver}, Benjamin A. and {Tocknell}, James and {Jamieson}, William and {van Kerkwijk}, Marten H. and {Robitaille}, Thomas P. and {Merry}, Bruce and {Bachetti}, Matteo and {G{"u}nther}, H. Moritz and {Aldcroft}, Thomas L. and {Alvarado-Montes}, Jaime A. and {Archibald}, Anne M. and {B{'o}di}, Attila and {Bapat}, Shreyas and {Barentsen}, Geert and {Baz{'a}n}, Juanjo and {Biswas}, Manish and {Boquien}, M{'e}d{'e}ric and {Burke}, D.~J. and {Cara}, Daria and {Cara}, Mihai and {Conroy}, Kyle E. and {Conseil}, Simon and {Craig}, Matthew W. and {Cross}, Robert M. and {Cruz}, Kelle L. and {D'Eugenio}, Francesco and {Dencheva}, Nadia and {Devillepoix}, Hadrien A.~R. and {Dietrich}, J{"o}rg P. and {Eigenbrot}, Arthur Davis and {Erben}, Thomas and {Ferreira}, Leonardo and {Foreman-Mackey}, Daniel and {Fox}, Ryan and {Freij}, Nabil and {Garg}, Suyog and {Geda}, Robel and {Glattly}, Lauren and {Gondhalekar}, Yash and {Gordon}, Karl D. and {Grant}, David and {Greenfield}, Perry and {Groener}, Austen M. and {Guest}, Steve and {Gurovich}, Sebastian and {Handberg}, Rasmus and {Hart}, Akeem and {Hatfield-Dodds}, Zac and {Homeier}, Derek and {Hosseinzadeh}, Griffin and {Jenness}, Tim and {Jones}, Craig K. and {Joseph}, Prajwel and {Kalmbach}, J. Bryce and {Karamehmetoglu}, Emir and {Ka{l}uszy{'n}ski}, Miko{l}aj and {Kelley}, Michael S.~P. and {Kern}, Nicholas and {Kerzendorf}, Wolfgang E. and {Koch}, Eric W. and {Kulumani}, Shankar and {Lee}, Antony and {Ly}, Chun and {Ma}, Zhiyuan and {MacBride}, Conor and {Maljaars}, Jakob M. and {Muna}, Demitri and {Murphy}, N.~A. and {Norman}, Henrik and {O'Steen}, Richard and {Oman}, Kyle A. and {Pacifici}, Camilla and {Pascual}, Sergio and {Pascual-Granado}, J. and {Patil}, Rohit R. and {Perren}, Gabriel I. and {Pickering}, Timothy E. and {Rastogi}, Tanuj and {Roulston}, Benjamin R. and {Ryan}, Daniel F. and {Rykoff}, Eli S. and {Sabater}, Jose and {Sakurikar}, Parikshit and {Salgado}, Jes{'u}s and {Sanghi}, Aniket and {Saunders}, Nicholas and {Savchenko}, Volodymyr and {Schwardt}, Ludwig and {Seifert-Eckert}, Michael and {Shih}, Albert Y. and {Jain}, Anany Shrey and {Shukla}, Gyanendra and {Sick}, Jonathan and {Simpson}, Chris and {Singanamalla}, Sudheesh and {Singer}, Leo P. and {Singhal}, Jaladh and {Sinha}, Manodeep and {Sip{H{o}}cz}, Brigitta M. and {Spitler}, Lee R. and {Stansby}, David and {Streicher}, Ole and {{{S}}umak}, Jani and {Swinbank}, John D. and {Taranu}, Dan S. and {Tewary}, Nikita and {Tremblay}, Grant R. and {Val-Borro}, Miguel de and {Van Kooten}, Samuel J. and {Vasovi{'c}}, Zlatan and {Verma}, Shresth and {de Miranda Cardoso}, Jos{'e} Vin{'i}cius and {Williams}, Peter K.~G. and {Wilson}, Tom J. and {Winkel}, Benjamin and {Wood-Vasey}, W.~M. and {Xue}, Rui and {Yoachim}, Peter and {Zhang}, Chen and {Zonca}, Andrea and {Astropy Project Contributors}},
        title = "{The Astropy Project: Sustaining and Growing a Community-oriented Open-source Project and the Latest Major Release (v5.0) of the Core Package}",
      journal = {\apj},
         year = 2022,
        month = aug,
       volume = {935},
       number = {2},
          eid = {167},
        pages = {167},
          doi = {10.3847/1538-4357/ac7c74},
archivePrefix = {arXiv},
       eprint = {2206.14220},
 primaryClass = {astro-ph.IM},
       adsurl = {https://ui.adsabs.harvard.edu/abs/2022ApJ...935..167A}
}

@ARTICLE{Bohlin_1978,
       author = {{Bohlin}, R.~C. and {Savage}, B.~D. and {Drake}, J.~F.},
        title = "{A survey of interstellar H I from Lalpha absorption measurements. II.}",
      journal = {\apj},
         year = 1978,
        month = aug,
       volume = {224},
        pages = {132-142},
          doi = {10.1086/156357},
       adsurl = {https://ui.adsabs.harvard.edu/abs/1978ApJ...224..132B}
}

@ARTICLE{Baraffe_2015,
       author = {{Baraffe}, Isabelle and {Homeier}, Derek and {Allard}, France and {Chabrier}, Gilles},
        title = "{New evolutionary models for pre-main sequence and main sequence low-mass stars down to the hydrogen-burning limit}",
      journal = {\aap},
         year = 2015,
        month = may,
       volume = {577},
          eid = {A42},
        pages = {A42},
          doi = {10.1051/0004-6361/201425481},
archivePrefix = {arXiv},
       eprint = {1503.04107},
 primaryClass = {astro-ph.SR},
       adsurl = {https://ui.adsabs.harvard.edu/abs/2015A&A...577A..42B}
}

@ARTICLE{Kainulainen_2013,
       author = {{Kainulainen}, J. and {Ragan}, S.~E. and {Henning}, T. and {Stutz}, A.},
        title = "{High-fidelity view of the structure and fragmentation of the high-mass, filamentary IRDC G11.11-0.12}",
      journal = {\aap},
         year = 2013,
        month = sep,
       volume = {557},
          eid = {A120},
        pages = {A120},
          doi = {10.1051/0004-6361/201321760},
archivePrefix = {arXiv},
       eprint = {1305.6383},
 primaryClass = {astro-ph.GA},
       adsurl = {https://ui.adsabs.harvard.edu/abs/2013A&A...557A.120K}
}

@ARTICLE{Salpeter_1995,
       author = {{Salpeter}, Edwin E.},
        title = "{The Luminosity Function and Stellar Evolution.}",
      journal = {\apj},
         year = 1955,
        month = jan,
       volume = {121},
        pages = {161},
          doi = {10.1086/145971},
       adsurl = {https://ui.adsabs.harvard.edu/abs/1955ApJ...121..161S}
}

@ARTICLE{Kroupa_2001,
       author = {{Kroupa}, Pavel},
        title = "{On the variation of the initial mass function}",
      journal = {\mnras},
         year = 2001,
        month = apr,
       volume = {322},
       number = {2},
        pages = {231-246},
          doi = {10.1046/j.1365-8711.2001.04022.x},
archivePrefix = {arXiv},
       eprint = {astro-ph/0009005},
 primaryClass = {astro-ph},
       adsurl = {https://ui.adsabs.harvard.edu/abs/2001MNRAS.322..231K}
}

@ARTICLE{Chabrier_2003,
       author = {{Chabrier}, Gilles},
        title = "{Galactic Stellar and Substellar Initial Mass Function}",
      journal = {\pasp},
         year = 2003,
        month = jul,
       volume = {115},
       number = {809},
        pages = {763-795},
          doi = {10.1086/376392},
archivePrefix = {arXiv},
       eprint = {astro-ph/0304382},
 primaryClass = {astro-ph},
       adsurl = {https://ui.adsabs.harvard.edu/abs/2003PASP..115..763C}
}

@ARTICLE{Robin_2003,
       author = {{Robin}, A.~C. and {Reyl{\'e}}, C. and {Derri{\`e}re}, S. and {Picaud}, S.},
        title = "{A synthetic view on structure and evolution of the Milky Way}",
      journal = {\aap},
         year = 2003,
        month = oct,
       volume = {409},
        pages = {523-540},
          doi = {10.1051/0004-6361:20031117},
       adsurl = {https://ui.adsabs.harvard.edu/abs/2003A&A...409..523R}
}

@ARTICLE{Alves_2007,
       author = {{Alves}, J. and {Lombardi}, M. and {Lada}, C.~J.},
        title = "{The mass function of dense molecular cores and the origin of the IMF}",
      journal = {\aap},
         year = 2007,
        month = jan,
       volume = {462},
       number = {1},
        pages = {L17-L21},
          doi = {10.1051/0004-6361:20066389},
archivePrefix = {arXiv},
       eprint = {astro-ph/0612126},
 primaryClass = {astro-ph},
       adsurl = {https://ui.adsabs.harvard.edu/abs/2007A&A...462L..17A}
}

@ARTICLE{Konyves_2015,
       author = {{K{\"o}nyves}, V. and {Andr{\'e}}, Ph. and {Men'shchikov}, A. and {Palmeirim}, P. and {Arzoumanian}, D. and {Schneider}, N. and {Roy}, A. and {Didelon}, P. and {Maury}, A. and {Shimajiri}, Y. and {Di Francesco}, J. and {Bontemps}, S. and {Peretto}, N. and {Benedettini}, M. and {Bernard}, J.-Ph. and {Elia}, D. and {Griffin}, M.~J. and {Hill}, T. and {Kirk}, J. and {Ladjelate}, B. and {Marsh}, K. and {Martin}, P.~G. and {Motte}, F. and {Nguy{\^e}n Luong}, Q. and {Pezzuto}, S. and {Roussel}, H. and {Rygl}, K.~L.~J. and {Sadavoy}, S.~I. and {Schisano}, E. and {Spinoglio}, L. and {Ward-Thompson}, D. and {White}, G.~J.},
        title = "{A census of dense cores in the Aquila cloud complex: SPIRE/PACS observations from the Herschel Gould Belt survey}",
      journal = {\aap},
         year = 2015,
        month = dec,
       volume = {584},
          eid = {A91},
        pages = {A91},
          doi = {10.1051/0004-6361/201525861},
archivePrefix = {arXiv},
       eprint = {1507.05926},
 primaryClass = {astro-ph.GA},
       adsurl = {https://ui.adsabs.harvard.edu/abs/2015A&A...584A..91K}
}

@INPROCEEDINGS{Offner_2014,
       author = {{Offner}, S.~S.~R. and {Clark}, P.~C. and {Hennebelle}, P. and {Bastian}, N. and {Bate}, M.~R. and {Hopkins}, P.~F. and {Moraux}, E. and {Whitworth}, A.~P.},
        title = "{The Origin and Universality of the Stellar Initial Mass Function}",
    booktitle = {Protostars and Planets VI},
         year = 2014,
       editor = {{Beuther}, Henrik and {Klessen}, Ralf S. and {Dullemond}, Cornelis P. and {Henning}, Thomas},
        month = jan,
        pages = {53-75},
          doi = {10.2458/azu_uapress_9780816531240-ch003},
archivePrefix = {arXiv},
       eprint = {1312.5326},
 primaryClass = {astro-ph.SR},
       adsurl = {https://ui.adsabs.harvard.edu/abs/2014prpl.conf...53O}
}

@ARTICLE{Cheng_2018,
       author = {{Cheng}, Yu and {Tan}, Jonathan C. and {Liu}, Mengyao and {Kong}, Shuo and {Lim}, Wanggi and {Andersen}, Morten and {Da Rio}, Nicola},
        title = "{The Core Mass Function in the Massive Protocluster G286.21+0.17 Revealed by ALMA}",
      journal = {\apj},
         year = 2018,
        month = feb,
       volume = {853},
       number = {2},
          eid = {160},
        pages = {160},
          doi = {10.3847/1538-4357/aaa3f1},
archivePrefix = {arXiv},
       eprint = {1706.06584},
 primaryClass = {astro-ph.GA},
       adsurl = {https://ui.adsabs.harvard.edu/abs/2018ApJ...853..160C}
}

@ARTICLE{Andre_2010,
       author = {{Andr{\'e}}, Ph. and {Men'shchikov}, A. and {Bontemps}, S. and {K{\"o}nyves}, V. and {Motte}, F. and {Schneider}, N. and {Didelon}, P. and {Minier}, V. and {Saraceno}, P. and {Ward-Thompson}, D. and {di Francesco}, J. and {White}, G. and {Molinari}, S. and {Testi}, L. and {Abergel}, A. and {Griffin}, M. and {Henning}, Th. and {Royer}, P. and {Mer{\'\i}n}, B. and {Vavrek}, R. and {Attard}, M. and {Arzoumanian}, D. and {Wilson}, C.~D. and {Ade}, P. and {Aussel}, H. and {Baluteau}, J.-P. and {Benedettini}, M. and {Bernard}, J.-Ph. and {Blommaert}, J.~A.~D.~L. and {Cambr{\'e}sy}, L. and {Cox}, P. and {di Giorgio}, A. and {Hargrave}, P. and {Hennemann}, M. and {Huang}, M. and {Kirk}, J. and {Krause}, O. and {Launhardt}, R. and {Leeks}, S. and {Le Pennec}, J. and {Li}, J.~Z. and {Martin}, P.~G. and {Maury}, A. and {Olofsson}, G. and {Omont}, A. and {Peretto}, N. and {Pezzuto}, S. and {Prusti}, T. and {Roussel}, H. and {Russeil}, D. and {Sauvage}, M. and {Sibthorpe}, B. and {Sicilia-Aguilar}, A. and {Spinoglio}, L. and {Waelkens}, C. and {Woodcraft}, A. and {Zavagno}, A.},
        title = "{From filamentary clouds to prestellar cores to the stellar IMF: Initial highlights from the Herschel Gould Belt Survey}",
      journal = {\aap},
         year = 2010,
        month = jul,
       volume = {518},
          eid = {L102},
        pages = {L102},
          doi = {10.1051/0004-6361/201014666},
archivePrefix = {arXiv},
       eprint = {1005.2618},
 primaryClass = {astro-ph.GA},
       adsurl = {https://ui.adsabs.harvard.edu/abs/2010A&A...518L.102A}
}

@ARTICLE{Liu_2018,
       author = {{Liu}, Mengyao and {Tan}, Jonathan C. and {Cheng}, Yu and {Kong}, Shuo},
        title = "{The Core Mass Function across Galactic Environments. II. Infrared Dark Cloud Clumps}",
      journal = {\apj},
         year = 2018,
        month = aug,
       volume = {862},
       number = {2},
          eid = {105},
        pages = {105},
          doi = {10.3847/1538-4357/aacb7c},
archivePrefix = {arXiv},
       eprint = {1806.02213},
 primaryClass = {astro-ph.GA},
       adsurl = {https://ui.adsabs.harvard.edu/abs/2018ApJ...862..105L}
}

@ARTICLE{Simon_2006,
       author = {{Simon}, Robert and {Jackson}, James M. and {Rathborne}, Jill M. and {Chambers}, Edward T.},
        title = "{A Catalog of Midcourse Space Experiment Infrared Dark Cloud Candidates}",
      journal = {\apj},
         year = 2006,
        month = mar,
       volume = {639},
       number = {1},
        pages = {227-236},
          doi = {10.1086/499342},
archivePrefix = {arXiv},
       eprint = {astro-ph/0511079},
 primaryClass = {astro-ph},
       adsurl = {https://ui.adsabs.harvard.edu/abs/2006ApJ...639..227S}
}

@ARTICLE{Chambers_2009,
       author = {{Chambers}, E.~T. and {Jackson}, J.~M. and {Rathborne}, J.~M. and {Simon}, R.},
        title = "{Star Formation Activity of Cores within Infrared Dark Clouds}",
      journal = {\apjs},
         year = 2009,
        month = apr,
       volume = {181},
       number = {2},
        pages = {360-390},
          doi = {10.1088/0067-0049/181/2/360},
       adsurl = {https://ui.adsabs.harvard.edu/abs/2009ApJS..181..360C}
}

@ARTICLE{Andersen_2026,
       author = {{Andersen}, M. and {Brizawasi}, A. and {Cheng}, Y. and {Fedriani}, R. and {Armstrong}, J.~J. and {Robberto}, M. and {Aghakhanloo}, M. and {Tan}, J.~C.},
        title = "{LZ-STAR Survey: Low-metallicity star formation survey of Sh2-284: II. The initial mass function}",
      journal = {\aap},
         year = 2026,
        month = jul,
       volume = {711},
          eid = {A264},
        pages = {A264},
          doi = {10.1051/0004-6361/202555565},
archivePrefix = {arXiv},
       eprint = {2505.12802},
 primaryClass = {astro-ph.GA},
       adsurl = {https://ui.adsabs.harvard.edu/abs/2026A&A...711A.264A}
}

@ARTICLE{Kong_2019,
       author = {{Kong}, Shuo},
        title = "{The Core Mass Function in the Infrared Dark Cloud G28.37+0.07}",
      journal = {\apj},
         year = 2019,
        month = mar,
       volume = {873},
       number = {1},
          eid = {31},
        pages = {31},
          doi = {10.3847/1538-4357/aaffd5},
       adsurl = {https://ui.adsabs.harvard.edu/abs/2019ApJ...873...31K}
}

@ARTICLE{Louvet_2024,
       author = {{Louvet}, F. and {Sanhueza}, P. and {Stutz}, A. and {Men'shchikov}, A. and {Motte}, F. and {Galv{\'a}n-Madrid}, R. and {Bontemps}, S. and {Pouteau}, Y. and {Ginsburg}, A. and {Csengeri}, T. and {Di Francesco}, J. and {Dell'Ova}, P. and {Gonz{\'a}lez}, M. and {Didelon}, P. and {Braine}, J. and {Cunningham}, N. and {Thomasson}, B. and {Lesaffre}, P. and {Hennebelle}, P. and {Bonfand}, M. and {Gusdorf}, A. and {{\'A}lvarez-Guti{\'e}rrez}, R.~H. and {Nony}, T. and {Busquet}, G. and {Olguin}, F. and {Bronfman}, L. and {Salinas}, J. and {Fernandez-Lopez}, M. and {Moraux}, E. and {Liu}, H.~L. and {Lu}, X. and {Huei-Ru}, V. and {Towner}, A. and {Valeille-Manet}, M. and {Brouillet}, N. and {Herpin}, F. and {Lefloch}, B. and {Baug}, T. and {Maud}, L. and {L{\'o}pez-Sepulcre}, A. and {Svoboda}, B.},
        title = "{ALMA-IMF: XV. Core mass function in the high-mass star formation regime}",
      journal = {\aap},
         year = 2024,
        month = oct,
       volume = {690},
          eid = {A33},
        pages = {A33},
          doi = {10.1051/0004-6361/202345986},
archivePrefix = {arXiv},
       eprint = {2407.18719},
 primaryClass = {astro-ph.GA},
       adsurl = {https://ui.adsabs.harvard.edu/abs/2024A&A...690A..33L}
}

@ARTICLE{Pouteau_2022,
       author = {{Pouteau}, Y. and {Motte}, F. and {Nony}, T. and {Galv{\'a}n-Madrid}, R. and {Men'shchikov}, A. and {Bontemps}, S. and {Robitaille}, J.-F. and {Louvet}, F. and {Ginsburg}, A. and {Herpin}, F. and {L{\'o}pez-Sepulcre}, A. and {Dell'Ova}, P. and {Gusdorf}, A. and {Sanhueza}, P. and {Stutz}, A.~M. and {Brouillet}, N. and {Thomasson}, B. and {Armante}, M. and {Baug}, T. and {Bonfand}, M. and {Busquet}, G. and {Csengeri}, T. and {Cunningham}, N. and {Fern{\'a}ndez-L{\'o}pez}, M. and {Liu}, H.-L. and {Olguin}, F. and {Towner}, A.~P.~M. and {Bally}, J. and {Braine}, J. and {Bronfman}, L. and {Joncour}, I. and {Gonz{\'a}lez}, M. and {Hennebelle}, P. and {Lu}, X. and {Menten}, K.~M. and {Moraux}, E. and {Tatematsu}, K. and {Walker}, D. and {Whitworth}, A.~P.},
        title = "{ALMA-IMF. III. Investigating the origin of stellar masses: top-heavy core mass function in the W43-MM2\&MM3 mini-starburst}",
      journal = {\aap},
         year = 2022,
        month = aug,
       volume = {664},
          eid = {A26},
        pages = {A26},
          doi = {10.1051/0004-6361/202142951},
archivePrefix = {arXiv},
       eprint = {2203.03276},
 primaryClass = {astro-ph.GA},
       adsurl = {https://ui.adsabs.harvard.edu/abs/2022A&A...664A..26P}
}

@ARTICLE{Pecaut_2013,
       author = {{Pecaut}, Mark J. and {Mamajek}, Eric E.},
        title = "{Intrinsic Colors, Temperatures, and Bolometric Corrections of Pre-main-sequence Stars}",
      journal = {\apjs},
         year = 2013,
        month = sep,
       volume = {208},
       number = {1},
          eid = {9},
        pages = {9},
          doi = {10.1088/0067-0049/208/1/9},
archivePrefix = {arXiv},
       eprint = {1307.2657},
 primaryClass = {astro-ph.SR},
       adsurl = {https://ui.adsabs.harvard.edu/abs/2013ApJS..208....9P}
}

@ARTICLE{Ngyen_2022,
       author = {{Nguyen}, C.~T. and {Costa}, G. and {Girardi}, L. and {Volpato}, G. and {Bressan}, A. and {Chen}, Y. and {Marigo}, P. and {Fu}, X. and {Goudfrooij}, P.},
        title = "{PARSEC V2.0: Stellar tracks and isochrones of low- and intermediate-mass stars with rotation}",
      journal = {\aap},
         year = 2022,
        month = sep,
       volume = {665},
          eid = {A126},
        pages = {A126},
          doi = {10.1051/0004-6361/202244166},
archivePrefix = {arXiv},
       eprint = {2207.08642},
 primaryClass = {astro-ph.SR},
       adsurl = {https://ui.adsabs.harvard.edu/abs/2022A&A...665A.126N}
}

@ARTICLE{Marley_2021,
       author = {{Marley}, Mark S. and {Saumon}, Didier and {Visscher}, Channon and {Lupu}, Roxana and {Freedman}, Richard and {Morley}, Caroline and {Fortney}, Jonathan J. and {Seay}, Christopher and {Smith}, Adam J.~R.~W. and {Teal}, D.~J. and {Wang}, Ruoyan},
        title = "{The Sonora Brown Dwarf Atmosphere and Evolution Models. I. Model Description and Application to Cloudless Atmospheres in Rainout Chemical Equilibrium}",
      journal = {\apj},
         year = 2021,
        month = oct,
       volume = {920},
       number = {2},
          eid = {85},
        pages = {85},
          doi = {10.3847/1538-4357/ac141d},
archivePrefix = {arXiv},
       eprint = {2107.07434},
 primaryClass = {astro-ph.SR},
       adsurl = {https://ui.adsabs.harvard.edu/abs/2021ApJ...920...85M}
}

@ARTICLE{Phillips_2020,
       author = {{Phillips}, M.~W. and {Tremblin}, P. and {Baraffe}, I. and {Chabrier}, G. and {Allard}, N.~F. and {Spiegelman}, F. and {Goyal}, J.~M. and {Drummond}, B. and {H{\'e}brard}, E.},
        title = "{A new set of atmosphere and evolution models for cool T-Y brown dwarfs and giant exoplanets}",
      journal = {\aap},
         year = 2020,
        month = may,
       volume = {637},
          eid = {A38},
        pages = {A38},
          doi = {10.1051/0004-6361/201937381},
archivePrefix = {arXiv},
       eprint = {2003.13717},
 primaryClass = {astro-ph.SR},
       adsurl = {https://ui.adsabs.harvard.edu/abs/2020A&A...637A..38P}
}

@ARTICLE{Choi_2026,
       author = {{Choi}, Jieun and {Dotter}, Aaron and {Conroy}, Charlie and {Cantiello}, Matteo and {Paxton}, Bill and {Johnson}, Benjamin D.},
        title = "{Mesa Isochrones and Stellar Tracks (MIST). I. Solar-scaled Models}",
      journal = {\apj},
         year = 2016,
        month = jun,
       volume = {823},
       number = {2},
          eid = {102},
        pages = {102},
          doi = {10.3847/0004-637X/823/2/102},
archivePrefix = {arXiv},
       eprint = {1604.08592},
 primaryClass = {astro-ph.SR},
       adsurl = {https://ui.adsabs.harvard.edu/abs/2016ApJ...823..102C}
}

@ARTICLE{Green_2018,
       author = {{Green}, Gregory M. and {Schlafly}, Edward F. and {Finkbeiner}, Douglas and {Rix}, Hans-Walter and {Martin}, Nicolas and {Burgett}, William and {Draper}, Peter W. and {Flewelling}, Heather and {Hodapp}, Klaus and {Kaiser}, Nicholas and {Kudritzki}, Rolf-Peter and {Magnier}, Eugene A. and {Metcalfe}, Nigel and {Tonry}, John L. and {Wainscoat}, Richard and {Waters}, Christopher},
        title = "{Galactic reddening in 3D from stellar photometry - an improved map}",
      journal = {\mnras},
         year = 2018,
        month = jul,
       volume = {478},
       number = {1},
        pages = {651-666},
          doi = {10.1093/mnras/sty1008},
archivePrefix = {arXiv},
       eprint = {1801.03555},
 primaryClass = {astro-ph.GA},
       adsurl = {https://ui.adsabs.harvard.edu/abs/2018MNRAS.478..651G}
}

@ARTICLE{Kumar_2007,
       author = {{Kumar}, M.~S.~N. and {Davis}, C.~J. and {Grave}, J.~M.~C. and {Ferreira}, B. and {Froebrich}, D.},
        title = "{WFCAM, Spitzer/IRAC and SCUBA observations of the massive star-forming region DR21/W75 - II. Stellar content and star formation}",
      journal = {\mnras},
         year = 2007,
        month = jan,
       volume = {374},
       number = {1},
        pages = {54-62},
          doi = {10.1111/j.1365-2966.2006.11145.x},
archivePrefix = {arXiv},
       eprint = {astro-ph/0610105},
 primaryClass = {astro-ph},
       adsurl = {https://ui.adsabs.harvard.edu/abs/2007MNRAS.374...54K}
}

@ARTICLE{Luhman_2024,
       author = {{Luhman}, K.~L. and {Alves de Oliveira}, C. and {Baraffe}, I. and {Chabrier}, G. and {Manjavacas}, E. and {Parker}, R.~J. and {Tremblin}, P.},
        title = "{JWST/NIRSpec Observations of Brown Dwarfs in the Orion Nebula Cluster}",
      journal = {\apj},
         year = 2024,
        month = nov,
       volume = {975},
       number = {2},
          eid = {162},
        pages = {162},
          doi = {10.3847/1538-4357/ad7b19},
archivePrefix = {arXiv},
       eprint = {2410.10000},
 primaryClass = {astro-ph.GA},
       adsurl = {https://ui.adsabs.harvard.edu/abs/2024ApJ...975..162L}
}

@ARTICLE{Luhman_2024b,
       author = {{Luhman}, K.~L. and {Alves de Oliveira}, C. and {Baraffe}, I. and {Chabrier}, G. and {Geballe}, T.~R. and {Parker}, R.~J. and {Pendleton}, Y.~J. and {Tremblin}, P.},
        title = "{A JWST Survey for Planetary Mass Brown Dwarfs in IC 348}",
      journal = {\aj},
         year = 2024,
        month = jan,
       volume = {167},
       number = {1},
          eid = {19},
        pages = {19},
          doi = {10.3847/1538-3881/ad00b7},
       adsurl = {https://ui.adsabs.harvard.edu/abs/2024AJ....167...19L}
}

@ARTICLE{Luhman_2025,
       author = {{Luhman}, K.~L. and {Alves de Oliveira}, C.},
        title = "{A New Spectral Class of Brown Dwarfs at the Bottom of the IMF in IC 348}",
      journal = {\apjl},
         year = 2025,
        month = jun,
       volume = {986},
       number = {1},
          eid = {L14},
        pages = {L14},
          doi = {10.3847/2041-8213/addc55},
archivePrefix = {arXiv},
       eprint = {2506.08969},
 primaryClass = {astro-ph.GA},
       adsurl = {https://ui.adsabs.harvard.edu/abs/2025ApJ...986L..14L}
}

@ARTICLE{Phelps_1994,
       author = {{Phelps}, Randy L. and {Janes}, Kenneth A.},
        title = "{Young Open Clusters as Probes of the Star Formation Process. I. an Atlas of Open Cluster Photometry}",
      journal = {\apjs},
         year = 1994,
        month = jan,
       volume = {90},
        pages = {31},
          doi = {10.1086/191857},
       adsurl = {https://ui.adsabs.harvard.edu/abs/1994ApJS...90...31P}
}

%=================================================================
\clearpage
\appendix
\restartappendixnumbering
%\twocolumngrid

\section{Photometric quality control}
\label{sec:appendix_a}
To assess the reliability of the photometric measurements, we applied a set of quality criteria to the DOLPHOT output catalogue. These criteria include the signal-to-noise ratio (SNR), sharpness, crowding, roundness, flags, and source type \cite[see also][]{Weisz_2023,Weisz_2024}. The SNR quantifies the significance of a source detection relative to the background noise, with higher values generally indicating more reliable photometric measurements. The \textit{Sharpness} parameter characterizes the width of the detected source profile relative to the expected point-spread function (PSF). A value close to zero indicates a good PSF match, whereas positive values indicate a source that is sharper than the expected PSF (e.g., a cosmic ray), and negative values indicate a broader profile, potentially associated with blended sources, clusters, or galaxies. The \textit{Crowding} parameter, expressed in magnitudes, estimates how much brighter a source would appear if neighbouring sources were not fitted simultaneously. An isolated source has a crowding value close to zero, while larger values indicate potentially significant contamination from nearby sources and less reliable photometry. The error \textit{Flag} identify potential issues associated with the photometric measurements: a flag of 0 indicates a well-recovered source; 1 indicates that the photometric aperture extends beyond the image boundary; 2 indicates the presence of too many bad or saturated pixels; 4 indicates that the source centre is saturated; and 8 represents an extreme case of one or more of these conditions. Following the DOLPHOT recommendations, \textit{Flag} values of 3 or less are generally considered acceptable, while values of 2 or less are preferred for precision photometry. Finally, the \textit{Object-type} parameter provides a morphological classification of detected sources: type 1 corresponds to a good stellar detection, type 2 to a star that is too faint for reliable PSF determination, type 3 to an elongated object, type 4 to an object that is too sharp, and type 5 to an extended object.

\begin{figure*}[ht!]
	\centering
	\includegraphics[width=\textwidth]{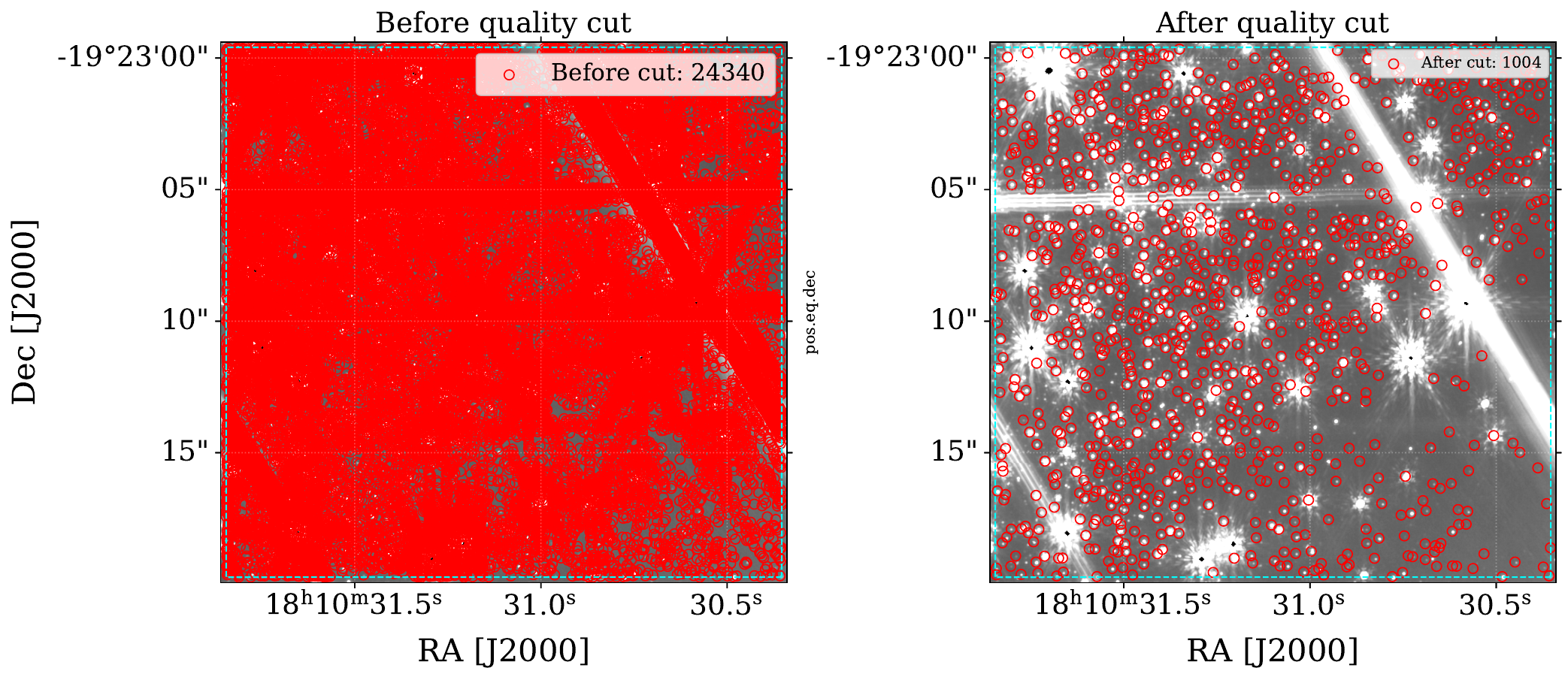}
	\caption{The left panel shows the F200W image overlaid with sources (in red) detected by DOLPHOT. b)The right panel shows the F200W image overlaid with sources (red markers) that satisfy the following selection criteria: Object Type $\leq 2$, Crowding $\leq 0.2$, Sharpness $\leq 0.01$, Flag $\leq 3$, and SNR $\geq 10$. }
	\label{afg1}
\end{figure*}

To generate a clean stellar photometric catalog, we performed quality cuts on the DOLPHOT output photometry catalog following \citet{Warfield_2023}. Speciﬁcally, we selected sources with Object Type $\leq$ 2, Crowding $\leq$ 0.2, Sharpness $\leq$ 0.01, Flag $\leq$ 3, and SNR $\geq$ 10.

The spatial distributions of the accepted and rejected sources within a representative subregion of SF1 are shown in Figure~\ref{afg1}. To further assess the effectiveness of the adopted quality criteria, we examined the distributions of the corresponding photometric parameters for the accepted and rejected sources in the same subregion, as shown in Figure~\ref{afg2}. As illustrated in Figure~\ref{afg1}, the application of the adopted photometric quality criteria substantially reduces spurious detections associated with saturated sources and their diffraction spikes, thereby minimizing contamination from these artifacts and improving the reliability of the final source catalogue.

\begin{figure*}[ht!]
	\centering
	\includegraphics[width=\textwidth]{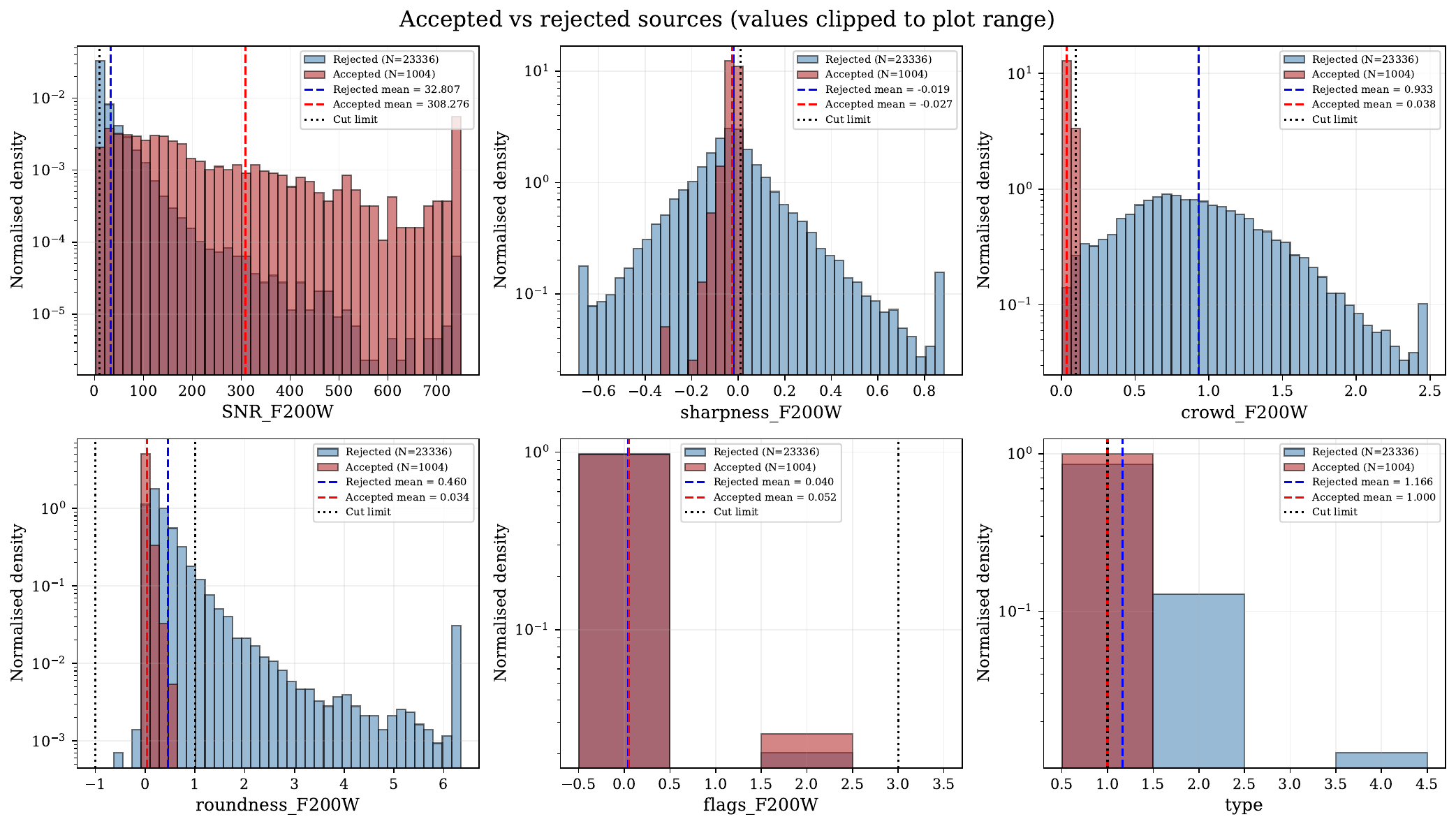}
	\caption{The panels show the distributions of SNR, sharpness, crowding, roundness, flag, and object type for sources retained after applying the quality cuts (red) and those rejected (blue).}
	\label{afg2}
\end{figure*}
\clearpage
\section{Tracing dust extinction in the IRDC}
\label{sec:ccd}

We used near- and mid-infrared colour--colour diagrams (CCDs) constructed from the JWST/NIRCam F200W, F356W, and F444W bands to investigate the reddened stellar population and trace the obscuring material toward G11.11$-$0.12. Unlike colour--magnitude diagrams, CCDs do not require a distance correction. Interstellar extinction displaces normal stellar photospheres along the reddening vector, although sources with intrinsic infrared excesses and background contaminants may occupy similar regions of the diagrams \citep[e.g.,][]{Gutermuth_2009}. We therefore use the CCDs primarily to estimate extinction rather than establish cloud membership.

We cross-matched Catalog-2 and Catalog-3 using the IDL \textit{srcor}\footnote{\url{https://www.nv5geospatialsoftware.com/docs/srcor.html}} procedure, which identifies corresponding sources based on their positional proximity. We adopted a positional matching tolerance of  $\sim$0\rlap.{$''$}1 to identify sources detected in both catalogues. This procedure yielded 32,461 and 29,959 matched sources toward SF1 and SF2, respectively. The resulting CCDs are shown in Figures~\ref{afg3}a and \ref{afg3}b. Sources within the IR-dark regions show a broader colour distribution than those in the surrounding fields, with a population extending along the reddening vector. We estimated the extinction of individual sources from their displacement relative to the intrinsic stellar locus. Following \citet{Indebetouw_2005}, we adopted $A_{3.6}/A_K=0.56$ and $A_{4.5}/A_K=0.43$, and converted $A_K$ to visual extinction using $A_V=8.8A_K$. Since these coefficients were derived for the \textit{Spitzer}/IRAC bands rather than JWST/NIRCam filters, the resulting extinction estimates are approximate. Intrinsic infrared excesses, background contamination, and variations in the extinction law may introduce additional uncertainties.

The resulting $A_{\rm V}$ distributions are presented in Figures~\ref{afg3}c and \ref{afg3}d. In the surrounding fields, the distributions show concentrations near $A_{\rm V}\sim$2 and $\sim$15 mag, followed by a decline toward higher extinction. In contrast, the IR-dark regions show a prominent low-extinction component near $A_{\rm V}\sim2$ mag, a relative deficit around $A_{\rm V}\sim$15 mag, and an extended distribution toward higher extinction ($A_{\rm V}>20$ mag). The low-extinction component is likely dominated by foreground stars, while the highly reddened population traces sightlines with substantial extinction. The decreasing number of sources at high extinction is likely influenced by photometric incompleteness, as background stars become increasingly difficult to detect through the densest parts of the cloud.

We adopt $A_{\rm V}=20$ mag as an approximate threshold to distinguish the lightly and highly extincted populations. Sources below this threshold are likely dominated by foreground stars, whereas those above it are more likely to lie behind or within the high-column-density material. This division is statistical and does not establish individual source membership.

We constructed separate extinction maps for sources with $A_{\rm V}<20$ mag and $A_{\rm V}>20$ mag using the nearest-neighbour (NN) technique \citep{Gutermuth_2009}, adopting $N_{\rm NN}=5$. The resulting maps were smoothed with a Gaussian kernel to improve the signal-to-noise ratio. The high-extinction maps for SF1 and SF2 (Figure~\ref{afg4}) have a pixel scale of 1.78$''$ and span $A_{\rm V}\sim20$--140 mag. They reveal a structured and clumpy extinction distribution that closely follows the IR-dark morphology. The derived extinction values are broadly consistent with the lower-resolution map of \citet{Kainulainen_2013}. However, the limited number of detectable background sources in the most opaque regions can result in spatial smoothing and incomplete sampling of the highest extinctions.

We converted the extinction maps into H$_2$ column-density maps using
\begin{equation}
N({\rm H_2}) = 0.95\times10^{21} A_{\rm V}~{\rm cm}^{-2},
\end{equation}
following \citet{Bohlin_1978}. The gas mass was calculated as
\begin{equation}
M=\mu m_{\rm H}a_{\rm pixel}\sum N({\rm H_2}),
\end{equation}
where $\mu=2.81$ is the mean molecular weight per H$_2$ molecule, $m_{\rm H}$ is the hydrogen atom mass, and $a_{\rm pixel}$ is the physical area of a map pixel. We integrated the column density above $N({\rm H_2})=5\times10^{22}$ cm$^{-2}$, corresponding to $A_{\rm V}\approx50$ mag. The resulting gas masses are $\sim8.2\times10^3\,M_\odot$ and $\sim8.6\times10^3\,M_\odot$ for SF1 and SF2, respectively. These estimates are comparable in order of magnitude to the ATLASGAL-based clump masses of $\sim3\times10^4\,M_\odot$ \citep{urquhart18,Dewangan_2023}.

\begin{figure*}
	\centering
	\includegraphics[width=\textwidth]{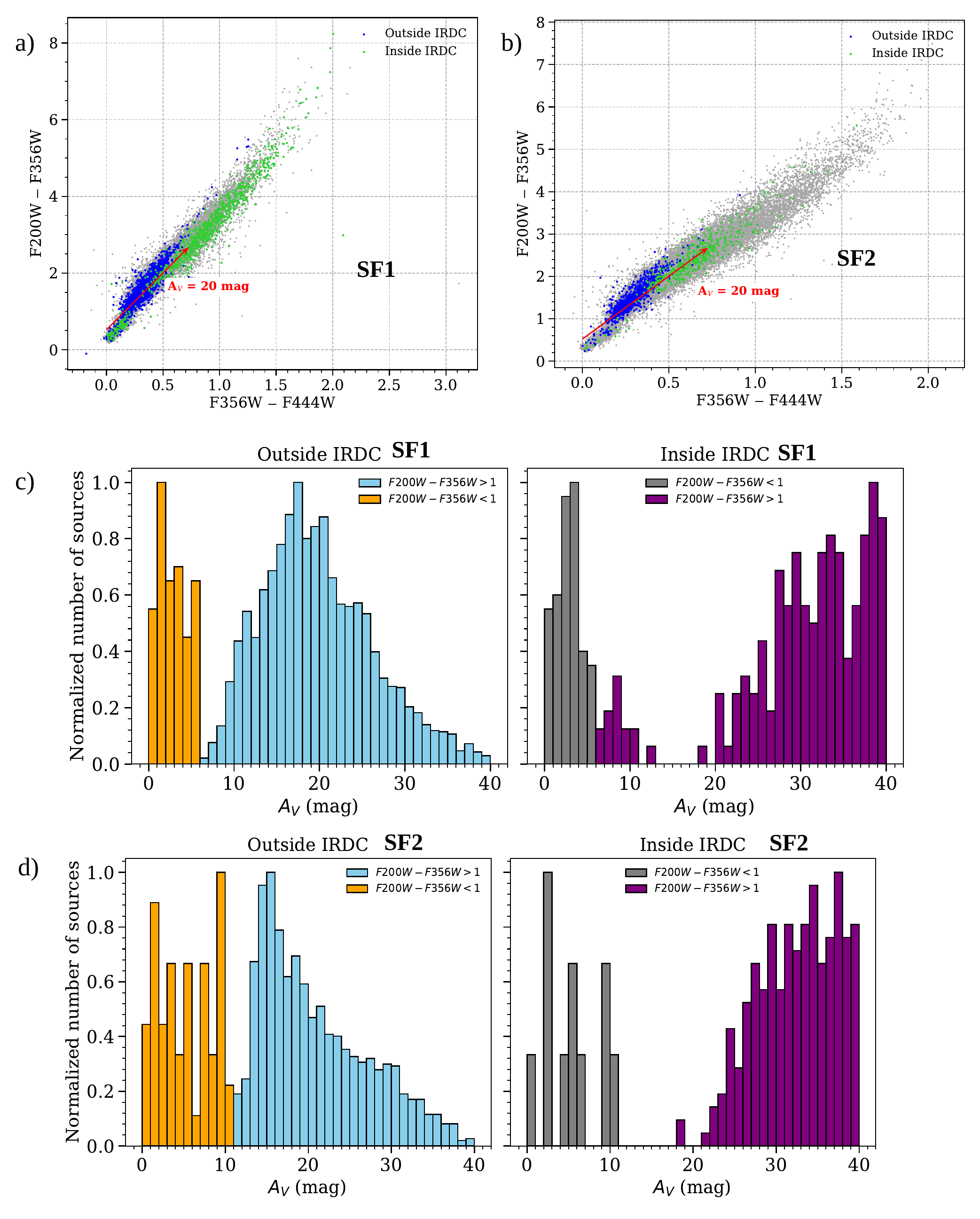}
	\caption{Panels (a) and (b) show the F200W - F356W versus F356W - F444W CCDs toward the SF1 and SF2 sub-regions are shown. The red arrow indicates the direction of interstellar extinction, with its length corresponding to \(A_{\rm V} = 20\) mag. The green and blue sources represent stars located inside and outside the IRDC regions, respectively, as represented by the green boxes in Figure~\ref{fg5}. Panels (c) and (d) show the histograms of the $A_{\rm V}$ distributions for stars located inside and outside the IRDCs toward SF1 and SF2, respectively, as shown in Figure~\ref{fg5}.}
	\label{afg3}
\end{figure*}

\begin{figure*}
	\centering
	\includegraphics[width=\textwidth]{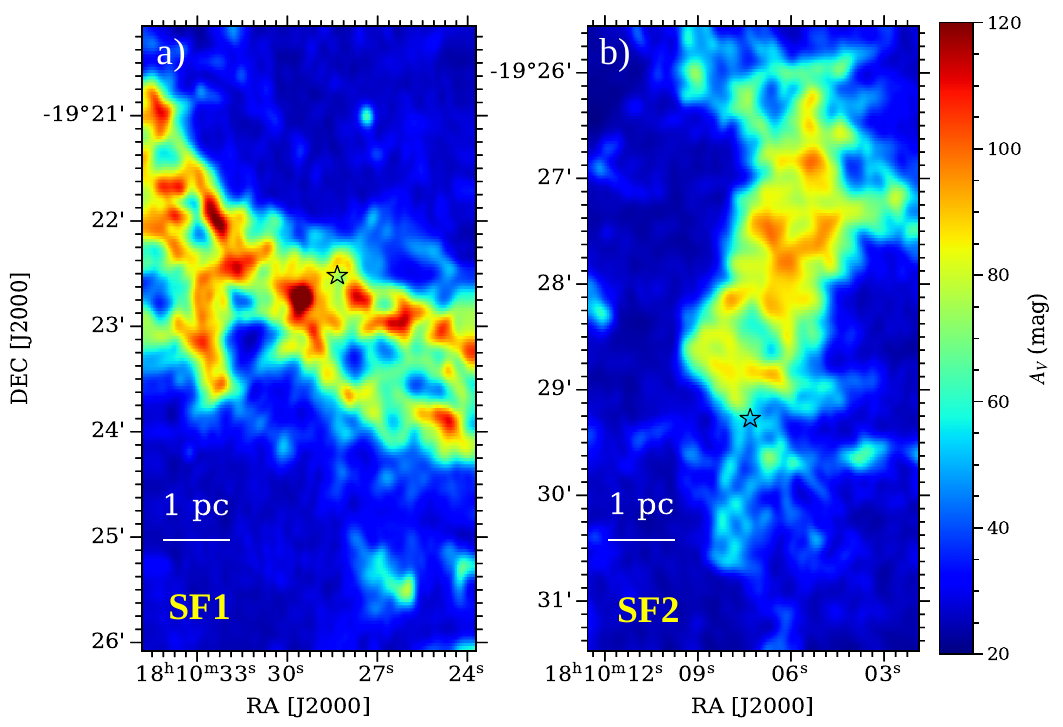}
	\caption{a) \(A_{\rm V}\) map toward SF1 generated using the NN technique for sources with \(A_{\rm V} > 20\) mag. (b) \(A_{\rm V}\) map toward SF2 generated using the NN technique for sources with \(A_{\rm V} > 20\) mag. The star in each panel highlights the location of the massive protostar. The scale bar corresponds to 1 pc at a distance of 2.92 kpc. }
	\label{afg4}
\end{figure*}

\end{document}